\documentclass[11pt]{article}
\usepackage{jheppub}
\usepackage{amsmath,amssymb,amsfonts,graphicx,braket}
\usepackage{amsthm}
\newtheorem{theorem}{Theorem}

\newtheorem{proposition}[theorem]{Proposition}

\newcommand{\ip}[2]{\langle #1,#2\rangle}

\DeclareMathOperator{\Dom}{D}

\def\identity{{\rlap{1} \hskip 1.6pt \hbox{1}}}
\newcommand{\be}{\begin{equation}}
\newcommand{\ee}{\end{equation}}
\newcommand{\bea}{\begin{eqnarray}}
\newcommand{\eea}{\end{eqnarray}}
\newcommand{\beas}{\begin{eqnarray*}}
\newcommand{\eeas}{\end{eqnarray*}}
\newcommand{\ba}{\begin{array}}
\newcommand{\ea}{\end{array}}

\title{Continuum scattering from discrete networks}
\author{Sophie G\'elinas, Mark Van Raamsdonk}
\emailAdd{sglinas@student.ubc.ca}
\emailAdd{mav@phas.ubc.ca}
\affiliation{Department of Physics and Astronomy, University of British Columbia,\\
6224 Agricultural Road, Vancouver, B.C., V6T 1Z1, Canada}

\date{}

\abstract{In this paper, we show that the most general unitary S-matrix for scattering of a 1D non-relativistic particle with arbitrary many input/output channels (or polarizations) can be obtained from a simple class of discrete models. First, we describe the most general self-adjoint Hamiltonian for a Hilbert space that is the direct sum of $N$ semi-infinite free non-relativistic particle systems and an arbitrary central Hilbert space to which these leads are coupled at their endpoints. From this construction, we derive the most general possible unitary S-matrix $S_{ij}(k)$ that governs the scattering of a particle that has an incoming wavepacket on the leads at asymptotically early times. The $S$ matrix  can be expressed in terms of a specific class of matrix-valued Herglotz-Nevanlinna functions. Our main novel result is to show how to obtain any such $S$-matrix from a discrete system where the leads are replaced by 1D tight-binding chains with nearest-neighbor hopping and the central system is a tight-binding Hamiltonian on a general graph, or more simply, a collection of oscillators. We explain how such models can also describe higher-dimensional particle-conserving scattering by generalizing to an infinite number of leads, one for each angular momentum sector. The paper draws from many existing results in the mathematical physics literature, aiming to give a pedagogical presentation for physicists.}

\begin{document}

\maketitle

\section{Introduction}

The scattering of a one-dimensional particle is a textbook problem in undergraduate quantum mechanics. In the simplest case, where we have a free particle for $x \to \infty$ and a potential that goes to infinity for $x \to -\infty$ so that only reflection is allowed, we seek energy eigenstate wavefunctions that behave as 
\begin{equation}
\psi(x) \to e^{-ikx} + r(k) e^{ikx}  \qquad \qquad x \to \infty  \; .
\label{ansatz}
\end{equation}
The function $r(k)$ is the reflection amplitude that allows us to determine the form of an outgoing wavepacket for any incoming wavepacket. It is probably the simplest example of an S-matrix for quantum scattering. The fact that the particle always reflects in this case so that $r(k) r^*(k)=1$ is equivalent to saying that the $1 \times 1$ S-matrix is unitary.

Instead of trying to calculate $r(k)$ for specific potentials, we can ask: what is the most general form of $r(k)$ for all possible potentials? In this paper, we will ask an even more general question: what is the most general $r(k)$ for all possible quantum systems whose Hilbert space is the direct sum of a semi-infinite 1D free particle system and an arbitrary central Hilbert space describing a system from which the particle scatters. 

\paragraph{Single-lead scattering} Section 2 of the paper answers this question by constructing the most general such quantum system with a self-adjoint Hamiltonian and deriving the S-matrix directly. Since the semi-infinite lead couples locally to the central system, the full effects of the central system on scattering can be captured by an energy-dependent boundary condition
\begin{equation}
\psi(0) = 0 \qquad \text{or} \qquad \psi'(0) + \Lambda(k^2) \psi(0) = 0 \; .
\end{equation}
Using (\ref{ansatz}), we find $r(k) = -1$ in the first case and 
\begin{equation}
r(k) = {ik - \Lambda(k^2) \over ik + \Lambda(k^2)}
\end{equation}
in the second case. The function $\Lambda$ is the boundary value \(\Lambda_+(E)=\lim_{\eta\downarrow0}\Lambda(E+i\eta)\) of a complex function $\Lambda(z)$ that is analytic in the upper half-plane $\text{Im}(z)>0$ with the property that $\operatorname{Im}\Lambda(z)\geq 0$ for every $z$ with $\operatorname{Im}z>0$. Functions with this property are called Herglotz-Nevanlinna functions and each have a unique representation as
\begin{equation}
\Lambda(z) = A + Bz + \int_{\mathbb{R}} d\rho(t) \left({1 \over t - z} - {t \over 1 + t^2} \right)
\end{equation}
where $A$ is real, $B \ge 0$, and $d\rho(t)$ is a positive measure with $\int_\mathbb{R} d \rho(t)/(1 + t^2) < \infty$. Every such $\Lambda(z)$ is realizable by a quantum system, but not all of them give a unitary S-matrix. When the central Hilbert space is infinite-dimensional, it can retain probability at late times; for example, it could include additional semi-infinite leads into which the particle could scatter. The most general possible unitary example is described by restricting the measure $d\rho$. In general this can have ``atomic'' parts (i.e. delta function pieces), ``absolutely continuous'' parts (of the form $d\rho =  w(t) dt$ for a locally integrable function $w(t)$), and singular continuous parts, localized to a measure zero set but with no delta function parts (e.g. the uniform measure on a Cantor set). We have a unitary S-matrix if and only if the function $w(t)$ describing the absolutely continuous part of the measure vanishes for $t > 0$.

\paragraph{Scattering with multiple leads or multiple polarizations} In section 3, we generalize to 1D-scattering in a system where we have $N$ leads coupled to a central system, or equivalently a single lead that supports a particle with $N$ degenerate polarizations. Again we construct the most general quantum system of this type by describing the domain and action of the most general self-adjoint Hamiltonian. In this case, taking each lead to have a coordinate $x \in [0,\infty)$, the scattering states take the form 
\begin{equation}
\psi_i(x) = \mathcal{I}_i e^{-ikx} + \mathcal{R}_i(k) e^{i k x} 
\end{equation}
and the S-matrix relates the outgoing amplitude to the incoming amplitude via:
\begin{equation}
\mathcal{R}_i(k) = S_{ij}(k) \mathcal{I}_j \; .
\end{equation}
We can describe the most general S-matrix as follows: on a subspace $\mathcal{D}$ of $\mathbb{C}^N$, $S$ acts as $-\identity$, generalizing the $\psi(0)=0$ boundary condition in the single-lead case. On the orthogonal subspace $\mathcal{D}^\perp$, we have 
\begin{equation}
S = (ik \identity + \Lambda(k^2))^{-1} (ik \identity - \Lambda(k^2))
\end{equation}
where $\Lambda(z)$ is a matrix-valued Herglotz-Nevanlinna function: it is analytic in the upper-half plane and $\text{Im}\Lambda \equiv (\Lambda - \Lambda^\dagger)/(2i)$ is positive semi-definite. This has a general representation
\begin{equation}
\Lambda(z) = A + Bz + \int_{\mathbb{R}} d\Sigma(t) \left({1 \over t - z} - {t \over 1 + t^2} \right) 
\end{equation}
where $A$ is Hermitian, $B$ is Hermitian and positive semidefinite, and $d \Sigma(t)$ is positive matrix-valued measure satisfying 
\begin{equation}
\int_\mathbb{R} \text{tr} {d \Sigma(t) \over 1 + t^2} < \infty \; .
\end{equation}
Again, $d \Sigma$ can have atomic, singular continuous, and absolutely continuous parts, and unitarity of the S-matrix is equivalent to the requirement that the absolutely continuous part vanishes for $t > 0$. 

Physically, the support of the measures $d \rho$ or $d \Sigma$ coincides with the spectrum of an auxiliary quantum system defined by forcing $\psi_i(0) = 0$ (e.g. by adding an infinite potential on all the leads) and ignoring any part of the central system that doesn't interact at all with the leads i.e. any part describing states that remain entirely in the central system for all times, even when the leads are attached. The unitarity restriction is equivalent to saying that this auxiliary system has no absolutely continuous part of its energy spectrum living at positive energies.

\paragraph{The general S-matrix from a discrete model}

In the general construction we have described, the central system can be essentially anything: a 1D particle system with a potential, a single spin, a collection of harmonic oscillators, or a quantum field theory. However, not all distinct choices of the central system will give rise to distinct S matrices. It is then natural to ask if we can find a simple class of quantum systems that realizes all the possibilities for the S-matrix. In section 4, we show that to realize all the possibilities, it is enough to study scattering in the long-wavelength limit of discrete models where the continuous leads are replaced by fermionic or bosonic tight-binding chains each with Hamiltonian
\begin{equation}
H_a = -\sum_{n < 0} \left((c^{(a)}_n)^\dagger c_{n-1}^{(a)} + (c_{n-1}^{(a)})^\dagger c_{n}^{(a)} \right)
\end{equation}
for the $a$th lead, the central system is replaced by a collection of fermionic or bosonic oscillators with Hamiltonian
\begin{equation}
H_c = \sum_{i,j} g_{ij} c_i^\dagger c_{j}  \qquad \qquad g_{ji}^* = g_{ij}
\end{equation}
and the couplings are 
\be
H^{\rm cpl}_a = -
\sum_{i=1}^M 
\left(
\lambda_{i}^{(a)}\,
c_i^\dagger c_{-1}^{(a)}
+
(\lambda_{i}^{(a)})^*
(c_{-1}^{(a)})^\dagger c_i
\right) \; .
\ee
We can further restrict to decoupled oscillators with $g_{ij} = \omega_i \delta_{ij}$. The full Hamiltonian conserves particle number, and in order to connect with the previous general setup, we restrict to the single-particle sector. We give an explicit algorithm that shows how a general S-matrix for the continuous scattering problem with $N$ leads can be obtained via a limit of a sequence of such models. 

\paragraph{One-dimensional description of higher-dimensional scattering}

In the final section, we note that by generalizing to an infinite number of leads, the general framework we have described can also describe higher-dimensional scattering. The basic idea is that we can decompose a higher-dimensional scattering system into a central region and an asymptotic region where the particle is free. The asymptotic part of the system decomposes into a direct sum of angular momentum sectors. The Hamiltonian for each of these sectors includes an angular momentum barrier potential term, but by a unitary equivalence, we can eliminate this term at the cost of introducing additional central system states. In the end, the original scattering system is equivalent to an infinite collection of 1D free particle leads, one for each angular momentum sector, coupled to a central system.

\subsection*{Relation to previous work and novelty}

Many of the results described in this paper, particularly those of Sections 2 and 3, are already known in some form. However, they are spread over several communities (nuclear reaction theory, the mathematical theory of self-adjoint extensions, quantum graphs, and linear systems theory) using rather different languages. The intent of our paper is to gather them into a single, self-contained answer to the question of what the most general S-matrix is in our class of theories, and then to show how this answer can be realized in a specific class of discrete systems. In section 7 below, we attempt to provide a guide to the earlier work, organized by the ingredients of our construction, indicating in each case what was known and where it enters. 

Here, we summarize what we believe is novel in our treatment. First, Sections 2 and 3 give a self-contained derivation, starting only from locality and self-adjointness and written to be accessible to physicists, of a result that to our knowledge is not available in one place: a complete description of the scattering matrices that can arise for $N$ free leads coupled locally to an arbitrary quantum system, with an explicit Hamiltonian realizing each of them. We also identify which features of the central system produce which terms in $\Lambda$, we interpret the measure as the spectrum of the central system with the leads walled off, and we give a sharp criterion for unitarity, which shows, for example, that a central system with singular continuous spectrum still returns every incoming wavepacket. Our main new result is the work in Section 4, showing via explicit construction that this entire class of scattering matrices can come from long-wavelength scattering in simple discrete tight-binding model. Finally, we are not aware of a previous treatment of the results in section 5 reducing higher-dimensional scattering to scattering with a countably infinite collection of 1D free particle leads. Together, these results give a completely solvable instance of a more general question, to which we return in the Discussion section 6: can every unitary S-matrix be obtained as a limit of discrete quantum systems?

\section{Scattering in one dimension}

As a warm-up, we consider the quantum scattering of a single non-relativistic particle in one dimension from a broad class of targets. Most familiar is the scattering of the particle from a potential. Taking $V(x)$ to vanish for $x > 0$ and $V(x) \to \infty$  for $x \to -\infty$, solutions to the time-independent Schr\"odinger equation for a particle incident from $x > 0$ take the form
\be
\label{freepart}
\psi(x) = e^{-ikx} + r(k) e^{ikx} \qquad \qquad x > 0
\ee
in the region where the potential vanishes. The function $r(k)$ is the reflection amplitude, determined by solving the time-independent Schr\"odinger equation for energy $\hbar^2 k^2/2m$. With our assumption that the potential goes to infinity, the reflection probability $|r(k)|^2$ is equal to 1, so $r(k) = e^{i \phi(k)}$ for real $\phi$ and all information about the outcomes of scattering experiments is contained in the single real phase function $\phi(k)$. For example, the time-delay for a particle whose wavepacket is built from a narrow range of momenta centered at $k$ (known as the Wigner time delay~\cite{Wigner1955}) is 
\begin{equation}
\tau = \hbar {d \phi \over dE} = {m \over \hbar k} {d \phi(k) \over dk} \; .
\end{equation}
A natural question in this context is: considering all possible potentials $V(x)$ with our constraints, what class of functions $r(k)$ is achievable? The restrictions on possible $r(k)$ encode important physical properties such as unitary (the restriction $|r(k)| = 1$) and causality (related to restrictions on how negative $\tau(k)$ can be~\cite{Wigner1955,VanKampen1953,Nussenzveig1972}). 

Our goal in this section is to understand the class of allowed functions $r(k)$ not just for the case of potential scattering, but in {\it any} quantum system that includes a semi-infinite 1D free particle system extended by some arbitrary other system. This could be a collection of spins, a {\it quantum graph} (i.e. a network of 1D particle systems with junctions~\cite{Kuchment2008,BerkolaikoKuchment2013}), or even a quantum field theory. 

We refer to the semi-infinite free particle system from/to which the particle scatters as the lead; this is associated with a Hilbert space $L^2(0, \infty)$ of square-integrable functions on a half-line. Taking units where $\hbar = 2m = 1$ we assume that for particles localized to this lead system, the Hamiltonian acts as $H_0\psi = -\psi''$.\footnote{To be more precise, we can specify that this holds for functions in the domain $\{\psi \in H^2(0,\infty):\psi(0) = \psi'(0) = 0 \}$ where $H^2(0,\infty)$ is the Sobolev space $H^2(0,\infty) = \{\psi \in L^2(0,\infty) : \psi', \psi'' \in L^2(0,\infty)\}$ and the derivatives here are weak derivatives. This is the largest domain on which the differential operator $-d^2/dx^2$ has its image in the Hilbert space. For functions in $H^2(0,\infty)$, $\psi(0)$ and $\psi'(0)$ are well defined, but higher derivatives at $x=0$ need not be.} 

We want to couple the lead to another quantum system that the 1D particle can scatter from. The full Hilbert space for the coupled system is
\be
\mathcal{H} = L^2(0, \infty) \oplus \mathcal{H}_c \; .
\ee
where $\mathcal{H}_c$ is the Hilbert space for the quantum system to which the lead is attached. We will call this the ``central system'' in anticipation of later sections where we will have multiple leads coupled to this. The central Hilbert space $\mathcal{H}_c$ may be finite or infinite-dimensional. We write a general state of the system as
\be
\Psi = (\psi(x), \ket{\chi})
\ee
where $\psi(x)$ is the state of the lead and $\ket{\chi}$ is the state of the central system. In our construction with the direct sum Hilbert space, the lead and central system describe alternative sectors of a single-excitation Hilbert space; we can assign a probability $P_l = \int_{0}^\infty |\psi(x)|^2$ for finding the excitation as a particle in the lead, and a probability $P_c = \langle \chi | \chi \rangle$ for finding the particle as an excitation of the central system, with the constraint that
\begin{equation}
P_l + P_c = 1 \; .
\end{equation}
We emphasize that we are {\it not} considering a tensor product structure where the lead and central system represent independent degrees of freedom that could be entangled. 

To complete the specification of our quantum system, we need to describe the action of the Hamiltonian $H$ and specify any boundary conditions that restrict its domain $D(H)$. Both the action and boundary conditions should be linear in $(\psi(x),|\chi \rangle)$. Assuming a local coupling between the central system and the lead at $x=0$, the boundary condition and the action of the Hamiltonian on the central system should depend only on $\psi(0)$ and $\psi'(0)$. Thus, we will consider the general Hamiltonian
\begin{equation}
H(\psi(x), |\chi \rangle) = (-\psi''(x), \ket{\hat\chi}) \qquad \qquad 
    \ket{\hat\chi} = h_c\ket{\chi} + |c \rangle \psi(0) + |d \rangle\psi'(0) \; .
\end{equation}
where $h_c : \mathcal{H}_c\rightarrow\mathcal{H}_c$ and $|c \rangle, |d \rangle \in \mathcal{H}_c$. The boundary condition  is
\begin{equation}
A\psi(0) + B\psi'(0) + G\ket{\chi} = 0 
\label{be1}
\end{equation}
where $A$ and $B$ are complex scalars and $G$ is a map from $\mathcal{H}_c$ to $\mathbb{C}$. This class of systems exhausts all possibilities for a finite-dimensional central system,\footnote{Systems of this type are known in the mathematical physics literature as zero-range interactions with internal structure~\cite{Pavlov1984,Pavlov1987,Kurasov1992,AlbeverioKurasov2000}.} however we will see below that additional possibilities exist when $\mathcal{H}_c$ is infinite dimensional.

We will now understand the constraints on $h_c$, $|c \rangle$, $|d \rangle$, $A$, $B$, and $G$ that arise from demanding that the quantum system defines a self-adjoint Hamiltonian (conserving total probability) and that scattering from the lead has reflection probability one.

\subsection{Constraining the Hamiltonian and boundary condition}

We first note that
\begin{equation}
    \braket{\Psi|\Psi} = \int_0^\infty dx \ \psi^*(x)\psi(x) + \braket{\chi|\chi} \; ,
\end{equation}
so conservation of probability amounts to requiring
\begin{align}
    0 &= \frac{d}{dt}\braket{\Psi|\Psi} \cr
      &= \int_0^\infty  dx \ [-i\psi''^*(x)\psi(x) + i\psi^*(x)\psi''(x)] + i(\bra{\chi}h_c^\dagger +\psi^*(0)\langle c| + \psi'^*(0)\langle d|)\ket{\chi} \cr
      & \qquad -i\bra{\chi}(h_c\ket{\chi}+|c \rangle\psi(0) + |d \rangle\psi'(0)) \cr
&= i[\psi'^*(0)\psi(0) + \psi^*(0)\langle c\ket{\chi} + \psi'^*(0)\langle d\ket{\chi} + \bra{\chi}h_c^\dagger\ket{\chi} \cr
    & \qquad - \psi^*(0)\psi'(0) - \bra{\chi}c \rangle\psi(0) -\bra{\chi}d \rangle\psi'(0) - \bra{\chi}h_c\ket{\chi} ]\; .
\end{align}
Here, we have used the time-dependent Schrodinger equation $\frac{d}{dt}\Psi = -iH\Psi$ and the identity
\beas
\int_0^\infty  dx \ [-i\psi''^*(x)\psi(x) + i\psi^*(x)\psi''(x)] &=& i \int_0^\infty  dx {d \over dx} (-\psi'^*(x)\psi(x) + \psi^*(x)\psi'(x)) \cr
&=& i [\psi'^*(0)\psi(0) - \psi^*(0)\psi'(0)] 
\eeas
where we have used $\psi \in H^2 \implies \lim_{x \to \infty} \psi(x) = 0$ in evaluating the integral.

Our objective is now to constrain the boundary condition by forcing it to obey conservation of probability. To simplify notation, let $\psi(0)\rightarrow q$, $\psi'(0)\rightarrow p$, $\ket{\chi} \rightarrow \chi$, $|c \rangle \rightarrow c$ and $|d \rangle\rightarrow d$. 
Then the general (unconstrained) boundary condition is
\be
Aq + Bp + G\chi = 0
\ee
and conservation of probability requires
\begin{align}
    0 &= p^\dagger q + q^\dagger c^\dagger \chi + p^\dagger d^\dagger \chi + \chi^\dagger h_c^\dagger \chi \cr
    &- q^\dagger p - \chi^\dagger cq - \chi^\dagger dp - \chi^\dagger h_c \chi \; .
\end{align}
First consider the case where $B$ is non-zero. In this case, we can write 
\begin{equation}
    p = \hat{A}q + \hat{G}\chi
\end{equation}
where $\hat{A} = -A/B$ and $\hat{G} = -G/B$.
Substituting this into the conservation of probability equation, we get
\begin{align}
    0 &= q^\dagger \hat A^\dagger q + \chi^\dagger \hat{G}^\dagger q + q^\dagger c^\dagger \chi + q^\dagger \hat{A}^* d^\dagger \chi +\chi^\dagger \hat{G}^\dagger d^\dagger \chi + \chi^\dagger h_c^\dagger \chi \cr
    &- q^\dagger \hat{A}q - q^\dagger\hat{G}\chi - \chi^\dagger cq - \chi^\dagger d\hat{A}q - \chi^\dagger d\hat{G}\chi - \chi^\dagger h_c \chi \cr
    &= (q^\dagger \; \chi^\dagger) \left(\begin{array}{cc} \hat{A}^* - \hat{A} & \qquad  \hat{A}^* d^\dagger + c^\dagger - \hat{G} \cr
     \hat{G}^\dagger - c - d\hat{A}  & \qquad h_c^\dagger + \hat{G}^\dagger d^\dagger - h_c - d\hat{G} \end{array} \right)  
    \left(\begin{array}{c} q  \cr \chi\end{array} \right) \; .
\end{align}
Since this must vanish for general $q$ and $\chi$, we must have
\be
\hat{A}^* = \hat{A}  \qquad \qquad \hat{G}^\dagger = c + d\hat{A} \qquad \qquad  h_c^\dagger + \hat{G}^\dagger d^\dagger = h_c + d\hat{G}\; .
\ee
In terms of the original variables, we can rewrite these to give
\begin{equation}
BA^* = AB^* \qquad  \qquad h_c + dc^\dagger = h_c^\dagger + cd^\dagger \qquad \qquad G = A d^\dagger - B c^\dagger \; .
\end{equation}
Exactly the same equations are obtained if we instead assume $A \ne 0$ and eliminate $q$.\footnote{The case $(A,B) = (0,0)$ is not allowed since then $p$ and $q$ are unrestricted, the remaining boundary condition $G| \chi \rangle = 0$ is satisfied by $|\chi \rangle= 0$ and for this choice, the probability conservation equations reduce to $p q^\dagger - q p^\dagger = 0$ which does not hold without some relation between $q$ and $p$.} The first equation here says that $A$ and $B$ have the same complex phase. Thus, by multiplying the boundary condition by an overall phase, we can write an equivalent boundary condition where $A$ and $B$ are real. Using our result for $G$, this takes the form
\be
A(\psi(0) + \langle d\ket{\chi}) + B(\psi'(0) - \langle c\ket{\chi}) = 0 \; .
\label{BCgen}
\ee
The constraint on $h_c$ is equivalent to requiring that
\begin{equation}
h_c = H_c + {1 \over 2}(|c \rangle \bra{d} - |d \rangle \bra{c})
\end{equation}
where 
\begin{equation}
H_c^\dagger = H_c \; .
\end{equation}
Thus, the general class of systems we consider is specified by real
$A,B$ with $(A,B) \ne (0,0)$, states $|c\rangle,|d\rangle \in
\mathcal{H}_c$ and self-adjoint $H_c$ with boundary condition
\be
A(\psi(0) + \langle d|\chi\rangle)
+ B(\psi'(0) - \langle c|\chi\rangle) = 0 
\label{genBC}
\ee
and Hamiltonian
\be
H: (\psi,|\chi\rangle) \mapsto
\left(
-\psi'',
\left[H_c + \frac12
\bigl(|c\rangle\langle d|-|d\rangle\langle c|\bigr)\right]
|\chi\rangle
+ |c\rangle\psi(0) + |d\rangle\psi'(0)
\right)\; .
\ee
When $B \ne 0$, we can use the boundary condition to eliminate
$\psi'(0)$ from the expression for the Hamiltonian, leading to
the simpler 
\be
\boxed{
\begin{aligned}
H:(\psi,|\chi\rangle)&\mapsto
\left(-\psi'',K|\chi\rangle+|g\rangle\psi(0)\right) \; ,\\
\psi'(0)&=\alpha\psi(0)+\langle g|\chi\rangle \;,
\end{aligned}
}
\label{Bnonzero}
\ee
where we have defined
\begin{equation}
\begin{aligned}
\alpha&=-\frac{A}{B},\\
|g\rangle&=|c\rangle+\alpha|d\rangle,\\
K&=H_c+\frac12
\bigl(|c\rangle\langle d|+|d\rangle\langle c|\bigr)
+\alpha|d\rangle\langle d|.
\end{aligned}
\end{equation}
To cover the special case where $B = 0$, we can instead assume $A \ne 0$, and set up the boundary condition to fix $\psi(0)$. This gives
\be
\boxed{
\begin{aligned}
H:(\psi,|\chi\rangle)&\mapsto
\left(-\psi'',K_0|\chi\rangle+|w\rangle\psi'(0)\right),\\
\psi(0)&=\alpha \psi'(0) - \langle w|\chi\rangle,
\end{aligned}
}
\label{Anonzero}
\ee
where
\begin{equation}
\begin{aligned}
\alpha&=-\frac{B}{A},\\
|w\rangle&=|d\rangle+\alpha|c\rangle,\\
K_0&=H_c-\frac12
\bigl(|c\rangle\langle d|+|d\rangle\langle c|\bigr)
-\alpha|c\rangle\langle c|.
\end{aligned}
\end{equation}
Both $K$ and $K_0$ are Hermitian operators since their
differences from $H_c$ are Hermitian.

\subsubsection{Reflection amplitude}

We now derive the scattering amplitude for the general class of systems we have just described and impose the further constraint that the reflection probability is 1, corresponding physically to the requirement that the central system has no other channels for the particle to scatter into. 

We choose the wavefunction on the lead to take the standard form
\begin{equation}
    \psi(x) = Ie^{-ikx} + R(k)e^{ikx} 
\end{equation}
where the first and second terms represent the incident and reflected wave. We would like to find an expression for the reflection amplitude $r(k) = R(k)/I$. 

For the case (\ref{Bnonzero}) where the boundary condition fixes $\psi'(0)$ in terms of the other data, the time-independent Schr\"odinger equation $H|\Psi \rangle = k^2 |\Psi\rangle$ applied to the central-system component of the wavefunction gives
\begin{equation}
    k^2\ket{\chi} = \ket{\hat\chi} = K
|\chi\rangle
+ |g\rangle\psi(0)\; 
.
\end{equation}
Using our ansatz for $\psi$ and solving for $|\chi \rangle$, this gives, whenever $(k^2-K)$ is invertible,
\begin{equation}
    \ket{\chi} = (k^2\identity - K)^{-1}\ket{g} (I+R) \; .
\end{equation}
Substituting this into the boundary condition (second equation in (\ref{Bnonzero})) and solving for the reflection amplitude $r = R/I$, we get 
\begin{equation}
\boxed{
    r(k) = \frac{ik - \Lambda(k^2)}{ik+ \Lambda(k^2)}  } \; .
    \label{r_lambda}
\end{equation}
where
\begin{equation}
\boxed{
    \Lambda(k^2) = -\alpha - \bra{g} (k^2 - K)^{-1} \ket{g} }\; .
    \label{Lambda1}
\end{equation}
Analogous manipulations for the case (\ref{Anonzero}) where the boundary condition fixes $\psi(0)$ give the same form for $r(k)$ with
\begin{equation}
\boxed{
    \Lambda(k^2)
    =-(\alpha-\langle w|(k^2\identity-K_0)^{-1}|w\rangle)^{-1}}.
    \label{Lambda2}
\end{equation}
For the special case of boundary conditions $\psi(0) = 0$, we get $r(k) = -1$, corresponding to the limit $\Lambda \to \infty$.

\subsubsection{The Weyl function and effective boundary condition for the central system}

The function $\Lambda(k^2)$, sometimes called a Weyl function~\cite{Weyl1910,DerkachMalamud1991,BehrndtHassiDeSnoo2020} and closely related to the $R$-function of nuclear reaction theory~\cite{WignerEisenbud1947,LaneThomas1958}, has a simple interpretation. We note that the result for $r(k)$ follows directly from the ansatz
\begin{equation}
\psi(x) = e^{-ikx} + r(k) e^{ikx} \qquad \qquad x > 0 
\end{equation}
together with the energy-dependent boundary condition
\begin{equation}
\psi'(0) +\Lambda(k^2) \psi(0) =0 \; .
\end{equation}
This boundary condition summarizes the full physics of the central system as it pertains to the scattering problem. 

We will see that the allowed functions $\Lambda$ for arbitrary extensions of the half-line lead to a complete scattering system are precisely those whose complex extension $\Lambda(z)$ to the upper half-plane is a {\it Herglotz–Nevanlinna} function, defined by 

\paragraph{Definition:} {\it A Herglotz–Nevanlinna $\Lambda(z)$ is a complex function analytic on the upper half-plane $\text{Im}(z) > 0$ with $\text{Im} \Lambda(z) \ge 0$ for $\text{Im}(z)>0$.}

\vspace{0.3cm}
It is straightforward to check that the Weyl functions for the cases we have considered so far have this property.\footnote{That an energy-dependent boundary condition arising from a larger self-adjoint system is governed by a function of this class is a classical result of extension theory~\cite{Krein1946,Straus1954,DijksmaLangerDeSnoo1987}; in the physics literature, the same property was identified by Wigner for the $R$-function~\cite{Wigner1951}. } For (\ref{Lambda1}), since $K$ is a self-adjoint operator,  its spectrum is confined to the real axis and we can use a spectral representation to write
\begin{equation}
\Lambda(z) = - \alpha -
\bra{g} (z - K)^{-1} \ket{g} =  - \alpha -\int_\mathbb{R} {d \mu_g}(\lambda) {1 \over z - \lambda}
\end{equation}
where ${d \mu_g}$ is a positive measure satisfying
\begin{equation}
\int_\mathbb{R} d \mu_g(\lambda) = \langle{g} |g \rangle < \infty \; .
\end{equation}
For example, in the finite-dimensional case where $K$ has eigenvalues $\lambda_i$ and eigenvectors $|\lambda_i \rangle$, we have
\begin{equation}
\bra{g} (z - K)^{-1} \ket{g} = \sum_i {{|\langle g \ket{\lambda_i}|^2} \over z - \lambda_i}
\label{finspec}
\end{equation}
Taking $z = x + iy$, we can rewrite the general expression as 
\begin{equation}
\Lambda(z) =   - \alpha -\int_\mathbb{R} {d \mu_g}(\lambda) {x - \lambda \over (x - \lambda)^2 + y^2} + i \int_\mathbb{R} {d \mu_g}(\lambda) {y \over (x - \lambda)^2 + y^2}
\end{equation}
so the imaginary part is manifestly positive for $z$ in the upper half plane (positive $y$).

The expression (\ref{Lambda2}) is the negative reciprocal of a function with the same properties as (\ref{Lambda1}). This operation $f \to -1/f$ preserves the Herglotz-Nevanlinna property provided that $f$ is non-vanishing in the upper half plane, and we have already seen that its imaginary part is positive here.

A general Herglotz-Nevanlinna function can be represented uniquely as~\cite{GesztesyTsekanovskii2000,Teschl2014}:
\begin{equation}
\Lambda(z)
=a+bz+\int_{\mathbb R}
\left(\frac{1}{t-z}-\frac{t}{1+t^2}\right)d\rho(t),
\qquad a\in\mathbb R,\quad b\geq 0,
\label{eq:herglotz-representation}
\end{equation}
where $\rho$ is a nonnegative measure satisfying
\begin{equation}
\int_{\mathbb R}\frac{d\rho(t)}{1+t^2}<\infty.
\end{equation}
The subtraction term ensures convergence of the integral. Conversely, any function satisfying these properties is Herglotz-Nevanlinna.

In the model with (\ref{Lambda1}), we have $b=0$ and
$\int_\mathbb{R} d\rho(t) =\langle g|g\rangle<\infty$. For the $(\ref{Lambda2})$ case, the new examples not already covered by the first case are those with $\alpha=0$ (arising from $B=0$). These cases give exactly the Herglotz-Nevanlinna functions with nonzero $b$ in the representation (\ref{eq:herglotz-representation}).  Indeed, for $\alpha=0$ we have $\Lambda=-1/m$ with $m(z)=\langle w|(K_0-z)^{-1}|w\rangle$, and since $z\,m(z)\to-\langle w|w\rangle$ as $z\to i\infty$, $\Lambda(z)$ grows linearly, with $b=1/\langle w|w\rangle>0$. Conversely, if $\Lambda$ is any Herglotz-Nevanlinna function with $b>0$, then (\ref{eq:herglotz-representation}) gives $\operatorname{Im}\Lambda(z)\geq b\operatorname{Im}z$, so $m=-1/\Lambda$ is a Herglotz-Nevanlinna function satisfying $|m(z)|\leq 1/(b\operatorname{Im}z)$. Any such function can be written as $m(z)=\int_{\mathbb R}d\nu(t)/(t-z)$ with a finite positive measure $\nu$~\cite[Section~3.4]{Teschl2014}, which is $\langle w|(K_0-z)^{-1}|w\rangle$ for $\mathcal H_c=L^2(\mathbb R,d\nu)$, $K_0$ the operator of multiplication by $t$, and $w(t)=1$.

The only class of Herglotz-Nevanlinna functions not covered by the cases considered so far are those with $b=0$ and infinite total measure $\int_\mathbb{R} d\rho(t)$. We will see that these can be realized in the scattering amplitudes for a slightly more general construction that we now describe.

\subsubsection{Additional cases for an infinite-dimensional $\mathcal H_c$}
\label{sec:internal-boundary-couplings}

In this section, we'll understand explicitly the additional possibilities for scattering that can arise when the central system is infinite-dimensional.

It is helpful to begin with an example. We consider a particle on $[-L,\infty)$ with a Dirichlet boundary condition $\psi(-L)=0$ (e.g. from a potential that is infinite for $x < -L$). We can view this as an example of our general story where a 1D particle on a semi-infinite lead $(0,\infty)$ is coupled to a central system, which in this case is a 1D particle system on the finite interval $[-L,0]$. In this case $|\chi \rangle$ is represented by a wavefunction $\chi(x)$ on $[-L,0]$ and we can take 
\begin{equation}
H(\psi,\chi)=(-\psi'',-\chi''),
\end{equation}
with boundary conditions
\begin{equation}
\psi(0) = \chi(0) \qquad \psi'(0) = \chi'(0) \qquad \chi(-L) = 0 \; .
\end{equation}
This has two significant differences from our previous construction. First, both $\psi(0)$ and $\psi'(0)$ are fixed by the state $|\chi \rangle$ of the central system, whereas in our previous construction (\ref{be1}), only one linear combination of $\psi(0)$ and $\psi'(0)$ was taken to be fixed. Second, in the previous construction $|\chi \rangle$ appeared in the boundary condition though a map $G : \mathcal{H}_c \to \mathbb{C}$ that we implicitly took to be an overlap $G |\chi \rangle = \langle g | \chi \rangle$, for which $G$ is a bounded operator. On the other hand, $\chi(0)$ and $\chi'(0)$, while linear in $\chi$, cannot be represented in this way and correspond to unbounded $G$.

The more general systems not covered by our previous construction have both of these general features: first, $|\chi \rangle = 0$ will imply both $\psi(0)=0$ and $\psi'(0) = 0$ and second, the construction will necessarily make use of unbounded operators and infinite-dimensional Hilbert spaces. Readers who would like a refresher on some key aspects of operator theory for infinite dimensions, especially on the importance of specifying the operator domain, are encouraged at this point to read through the brief primer in Appendix \ref{sec:primer}.

The new construction can be formally described via a Hamiltonian
\begin{equation}
H: (\psi(x),|\chi \rangle) \to (-\psi''(x),T|\chi \rangle) 
\end{equation}
with boundary conditions
\begin{equation}
\psi(0) = G_0|\chi \rangle \qquad \psi'(0) = G_1|\chi \rangle \; .
\end{equation}
Unlike the construction of the previous section, the action of the Hamiltonian on the central state $|\chi \rangle$ does not involve $\psi(0)$ or $\psi'(0)$ explicitly, since these are already determined in terms of $|\chi \rangle$ by the boundary conditions. 

To complete the specification of the system, we need to specify properties of the operators $T$, $G_0$, and $G_1$ including a specification of their common domain $D(T)$. 

We have the following general result:
\begin{proposition}
\label{Prop1}
Let $T:D(T)\subseteq\mathcal H_c\to\mathcal H_c$ and
$G_0,G_1:D(T)\to\mathbb C$ be linear, and define $H$
by 
\begin{eqnarray}
        D(H) &=& \{(\psi(x),\chi) \in H^2(0,\infty) \oplus D(T): \psi(0) = G_0 \chi, \psi'(0) = G_1 \chi\}\\ 
        \label{eq:domain}
        H (\psi(x),\chi) &=& (-\psi''(x), T \chi)
        \label{eq:action}
    \end{eqnarray}
Then $H$ is self-adjoint if and only if:
\begin{enumerate}
\item
The operator $S=T\big|_{\ker G_0\cap\ker G_1}$ is densely defined, closed,\footnote{An operator $T$ is closed if whenever a sequence $x_n \in D(T)$ converges to $x$ and $Tx_n$ converges to $y$, then $x \in D(T)$ and $Tx = y$.} and symmetric, and
$T=S^\dagger$.
\item
The map
\begin{equation}
\chi\longmapsto(G_0\chi,G_1\chi)
\end{equation}
maps $D(T)$ onto $\mathbb C^2$.
\item
For every $\chi,\xi\in D(T)$,
\begin{equation}
\langle\chi,T\xi\rangle-\langle T\chi,\xi\rangle
=
\overline{G_1\chi}\,G_0\xi
-\overline{G_0\chi}\,G_1\xi.
\label{sym}
\end{equation}
\end{enumerate}
\end{proposition}
The last condition ensures symmetry of $H$ and thus probability conservation.
The second condition says that arbitrary lead boundary
values can be matched by suitably chosen central states.
The first specifies the operator domains needed for self-adjointness of $H$.\footnote{In the language of extension theory, the three conditions say that, up to sign conventions, $(\mathbb{C},G_0,G_1)$ is a boundary triple for $T=S^\dagger$~\cite{DerkachMalamud1991,BehrndtHassiDeSnoo2020}, and $H$ is the coupling of this triple to the corresponding one for the lead~\cite{DerkachHassiMalamudDeSnoo2009}.} We will give a proof of this result in
Appendix~\ref{app:single-boundary-proof} using some results of Section \ref{sec:Many} where we generalize to multiple leads.

For our example above, $S$ is the operator defined by
\begin{equation}
D(S) = \{\chi(x) \in H^2(-L,0): \chi(-L)=0, \chi(0) = \chi'(0) = 0\} \qquad \qquad S \chi = -\chi'' \; ,
\end{equation}
the boundary functions are defined by
\begin{equation}
G_0 \chi = \chi(0) \qquad G_1 \chi = \chi'(0) \; \; ,
\end{equation}
and we can show that the operator $T=S^*$ is  
\begin{equation}
D(T) = \{\chi(x) \in H^2(-L,0): \chi(-L)=0\} \qquad \qquad T \chi = -\chi'' \; .
\end{equation}

There are no examples of this type for a finite-dimensional central system, since here the adjoint of a symmetric operator is the original operator and so $T=S$. In this case, the left side of the third condition vanishes but the right side can be non-zero according to the second condition.

Finally, eliminating the central state at $\operatorname{Im}z>0$ gives
\begin{equation}
\psi'(0)+\Lambda(z)\psi(0)=0,\qquad
\Lambda(z)=-\frac{G_1 \chi_z}{G_0\chi_z},\qquad
T \chi_z = z \chi_z, \chi_z \ne 0 \; .
\end{equation}
The boundary identity implies
\begin{equation}
\operatorname{Im}\Lambda(z)
=(\operatorname{Im}z)
\frac{\|\chi_z\|^2}{|G_0\chi_z|^2}>0 \;.
\end{equation}
The resulting Weyl functions are analytic and can be shown (see, e.g.,~\cite[Chapter~4]{BehrndtHassiDeSnoo2020}) to precisely realize the
remaining class in (\ref{eq:herglotz-representation}) with $b=0$ and $\int_\mathbb{R} d\rho(t)=\infty$.

For example, in the interval case, we find that
\begin{equation}
\Lambda(z)=-\sqrt z\cot(L\sqrt z),\qquad
r(k)=-e^{2ikL} \; .
\label{eq:interval-response}
\end{equation}
This can be written in the form (\ref{eq:herglotz-representation}) with
\begin{equation}
\Lambda(z) = -{1 \over L} + \sum_{n=1}^\infty {2 t_n \over L} \left({1 \over t_n - z} - {1 \over t_n}\right) \qquad \qquad t_n \equiv \left({n \pi \over L}\right)^2\; .
\end{equation}
so we have $b=0$ and 
\begin{equation}
\int_\mathbb{R} d\rho(t) = {2 \over L} \sum_{n=1}^\infty t_n = \infty \qquad \qquad \int_\mathbb{R} {d\rho(t) \over 1 + t^2}  = {2 \over L} \sum_{n=1}^\infty {t_n \over 1+ t_n^2} < \infty \; .
\end{equation}

\subsection{Conditions for perfect reflection}

So far, we have not imposed the requirement that the particle always reflects back into the lead. This can fail in some cases, for example when the central system includes additional semi-infinite leads into
which the particle can scatter. 

We can understand the condition for perfect reflection as a constraint on the measure appearing in the general representation of a Herglotz-Nevanlinna function (\ref{eq:herglotz-representation}). A basic property of Herglotz--Nevanlinna functions is that the boundary value
\begin{equation}
\Lambda_+(E)=\lim_{\epsilon\downarrow0}\Lambda(E+i\epsilon)
\end{equation}
exists and is finite for every real $E$ outside a measure-zero set \cite[Theorem~2.2(i)]{GesztesyTsekanovskii2000}. Wherever this is true, we can use (\ref{r_lambda}) to write the reflection amplitude as
\begin{equation}
r(k)=\frac{ik-\Lambda_+(k^2)}{ik+\Lambda_+(k^2)},\qquad k>0.
\end{equation}
Defining $\Lambda_+(E)=u(E)+iv(E)$, the Herglotz-Nevanlinna property gives $v(E)\geq0$ and we have
\begin{equation}
1-|r(k)|^2=
\frac{4k\,v(k^2)}
{u(k^2)^2+[k+v(k^2)]^2}.
\label{eq:reflection-deficit}
\end{equation}
Thus, wherever the boundary value $\Lambda_+(k^2)$ is finite, demanding unit reflection probability $|r(k)| = 1$ gives $v(k^2)=0$. When $v$ is instead positive so that $|r(k^2)|<1$, there is some probability that the particle will escape to some other channel of the central system.

To translate this into a condition on the measure in (\ref{eq:herglotz-representation}), it is useful to recall that any positive measure has a unique decomposition into three parts
\begin{equation}
d \rho = d \rho_{ac} + d \rho_{a} + d \rho_{sc}
\end{equation}
where
\begin{enumerate}
\item
The {\it absolutely continuous} part  $\rho_{ac}$ takes the form
\begin{equation}
d \rho_{ac}(t) = w(t) dt
\end{equation}
for a function $w$ that is locally integrable, i.e. satisfies $\int_a^b w(t) dt$ for every finite interval $[a,b]$.
\item 
The {\it atomic} part $\rho_{a}$ is a countable sum of delta function pieces,
\begin{equation}
d \rho_{a}(t) = \sum_n a_n \delta(t - t_n) dt
\end{equation}
where $a_n > 0$.
\item 
The {\it singular continuous} $\rho_{sc}$ is localized to a measure zero set but satisfies 
\begin{equation}
\lim_{\epsilon \to 0} \int_{t_0 - \epsilon}^{t_0 + \epsilon} d \rho_{sc}(t) = 0
\end{equation}
for every $t_0$.
\end{enumerate}
The standard example of a singular continuous measure is the Cantor measure, localized and uniformly distributed over the Cantor set on $[0,1]$ with total measure 1. All of these, including the obscure-sounding singular continuous case can be realized in physical scattering systems; we will give examples below. We will now see that demanding perfect reflection for an arbitrary wavepacket is equivalent to demanding that the measure in (\ref{eq:herglotz-representation}) has no absolutely continuous part.

To show this, note that
\begin{equation}
v(E) = \operatorname{Im}\Lambda_+(E)  = \lim_{\epsilon \downarrow 0} \left(b\epsilon+\int_{\mathbb R}
\frac{\epsilon}{(t-E)^2+\epsilon^2}\,d\rho(t) \right) \; .
\end{equation}
Away from a measure zero set, any atomic or singular continuous contributions to the measure don't contribute, and  this simplifies to 
\begin{equation}
v(E) = \pi w(E) \; .
\end{equation}
For an incoming wavepacket with momentum-space wavefunction $f(k)$ normalized as $\int dk |f(k)|^2 = 1$, the reflected probability is 
\begin{equation}
P_{refl} = \int_0^\infty dk|r(k)|^2 |f(k)|^2 \; .
\end{equation}
Thus, we will have reflection probability 1 for all wavepackets if and only if $|r(k)|=1$ outside a measure zero set. If $w(E)$ vanishes for $E>0$, then $v(E) = 0$ and $|r(k)|=1$ away from a measure zero set in $(0,\infty)$. If $w(E)$ does not vanish for $E>0$, then there will be some interval on which $v(E) \ne 0$ and $|r(k)| < 1$. A wavepacket built from momenta in this interval will have imperfect reflection. 

In summary, we have that
\begin{equation}
\boxed{\quad
\text{Every incoming wavepacket reflects completely}
\quad\Longleftrightarrow\quad
\rho_{\rm ac}\big|_{(0,\infty)}=0.
\quad}
\label{eq:perfect-reflection-criterion}
\end{equation}
Our final result is that for a 1D scattering system with perfect reflection, the allowed reflection amplitudes are 
\begin{equation}
r(k) = {ik - \Lambda(k^2) \over ik + \Lambda(k^2)}
\end{equation}
where $\Lambda(E)$ is a Herglotz-Nevanlinna function whose representation (\ref{eq:herglotz-representation}) has an absolutely continuous part that vanishes for positive $E$. We allow $\Lambda = \infty \implies r(k) = -1$.

\subsection{Examples}

We can understand the further restrictions on $\Lambda$ that arise for specific special cases. Below, we consider the restrictions imposed by a finite-dimensional central system and by the case of 1D-potential scattering. We also give an explicit example that leads to a singular continuous measure.

\subsubsection*{Finite-dimensional central systems}

We first show that for a central system with finite Hilbert space dimension $M$, the possible reflection amplitudes are exactly those corresponding to $\Lambda$ where the measure $d \rho$ contains only atomic contributions.

First, when the system takes the generic form (\ref{Bnonzero}), we get
\begin{equation}
    \begin{aligned}
    \Lambda(z)&=-\alpha+\langle g|(K-z)^{-1}|g\rangle
    =-\alpha+\sum_{j} \frac{\gamma_j}{\lambda_j-z},\\
    \gamma_j&=|\langle \lambda_i|g\rangle|^2,
    \end{aligned}
    \label{eq:examples-finite-resolvent}
\end{equation}
where $|\lambda_i \rangle$ are the eigenvectors of $K$ that have non-zero overlap with the state $|g \rangle$ used in the definition of the system. There are at most $M$ such eigenvalues. Comparing with (\ref{eq:herglotz-representation}), we find that this example corresponds to
\begin{equation}
d\rho(t)=\sum_{j} \gamma_j\,\delta(t- \lambda_j) dt,
    \qquad b=0,\qquad
    a=-\alpha+\sum_{j=1}^{N}
          \frac{\gamma_j\lambda_j}{1+\lambda_j^2}.
    \label{eq:examples-finite-measure}
\end{equation}
so we have a atomic-particle measure with contributions from at most $M$ points. Conversely, arbitrary distinct real $\lambda_j$, positive $\gamma_j$, and arbitrary $a$
are realized by $K=\operatorname{diag}(\lambda_1,\ldots,\lambda_N)$
and $\langle g | \lambda_j \rangle =\sqrt{\gamma_j}$, with $\alpha$ chosen to obtain the desired $a$.

The remaining special case (\ref{Anonzero}) with $\alpha=0$ corresponds to the case of reflection amplitudes with $b>0$. In this case, $\Lambda$ is given by equation (\ref{Lambda2}), which gives:
\begin{equation}
    \Lambda(z)=-\frac{1}{m(z)},\qquad
    m(z)=\langle w|(K_0-z)^{-1}|w\rangle.
    \label{eq:examples-reciprocal}
\end{equation}
For $w\neq0$, $m(z)=-\bra{w}w \rangle/z+O(z^{-2})$ at large $z$ so $\Lambda(z) = z / \bra{w}w\rangle + {\cal O}(1)$, and we get positive 
$b=1/\bra{w}w\rangle$. In more detail, we have that
\begin{equation}
m(z) = \sum_i {\gamma_i \over \lambda_i - z}
\label{mform}
\end{equation}
where $ | \lambda_i \rangle$ are the eigenstates for $K_0$ and $\gamma_i = |\langle w | \lambda_i \rangle|^2$. Based on this form, we can write $\Lambda$ in the form $P_M(z)/P_{M-1}(z)$, for degree $M$ and $M-1$ polynomials, so $\Lambda$ has at most $M-1$ poles on the real axis and must be regular elsewhere in the $\text{Im}(z) > 0$ half plane. Thus, the measure in the representation (\ref{eq:herglotz-representation}) for $\Lambda$ is again entirely of the atomic type with contributions from at most $M-1$ points. Conversely, consider any $\Lambda$ with $b > 0$ and a purely atomic measure supported on a finite number of points. Then, by the argument following (\ref{eq:herglotz-representation}), $m(z) = -1/\Lambda(z)$ is Herglotz-Nevanlinna and vanishes for large $z$, so must take the form (\ref{mform}). Thus, we can realize this from a scattering system by choosing $K_0$ with eigenvalues $\lambda_i$ and $|w \rangle = \sum \sqrt{\gamma_i} |\lambda_i \rangle$.

Taking into account both types of finite dimensional system, we conclude that the allowed reflection amplitudes with a finite-dimensional central system are exactly those corresponding to $\Lambda$ infinite or an arbitrary Herglotz-Nevanlinna function with atomic measure supported on a finite number of points.

\subsubsection*{Potential scattering}

Another familiar situation is the case of potential scattering, where we extend to a one-particle system on $(-\infty, \infty)$ with a potential that vanishes for $x > 0$ and goes to infinity for $x \to -\infty$ (or at some finite negative $x$). 

This is a case of the type of system considered in section \ref{sec:internal-boundary-couplings}. Here we can consider the central system  to be  particle on a second half-line
with coordinate $s>0$, wavefunction $u(s)$ and Hamiltonian
$-d^2/ds^2+V(s)$, taking $V(s)$ to be some function on 
$[0,\infty)$ with $V(s)\to+\infty$ as $s\to\infty$. The boundary conditions at the junction are then
\begin{equation}
    \psi(0)=u(0),\qquad \psi'(0)=-u'(0).
\end{equation}
If $u_z$ is a solution to 
\begin{equation}
-u_z''+V u_z=z u_z
\end{equation}
that is square integrable at infinity (this is unique up to normalization), then the Weyl function determining the scattering amplitude is
\begin{equation}
    \Lambda(z)=\frac{u_z'(0)}{u_z(0)}.
    \label{eq:examples-potential-weyl}
\end{equation}
We can check that taking $z=k^2$ and matching with the solution
\begin{equation}
\psi = e^{-ikx} + r(k)e^{ikx}
\end{equation}
on the incoming lead  with the boundary conditions above gives $r(k)$ of the form (\ref{r_lambda}) with this choice of $\Lambda$. 

We note that $\Lambda(z)$ will have a pole on the real axis for for $z = E$ where $u_z(0) = 0$, i.e. when the Schr\"odinger equation
\begin{equation}
-u''+V u= Eu 
\end{equation}
has a normalizable solution with $u(0) = 0$. Thus, the poles of $\Lambda$ correspond exactly to the bound state energies for the potential defined as $V(s)$ for $s > 0$ and infinity for $s < 0$. Since $V \to \infty$ for $s \to \infty$, we have a discrete set of such energies $\lambda_n$ with $\lambda_1<\lambda_2<\cdots$ and
$\lambda_n\to+\infty$. If $\phi_n(s)$ is the corresponding
normalized wavefunction, it can be shown (\cite[Section~9.3, Eq.~(9.50) and Lemma~9.14]{Teschl2014}) that the measure in the definition of $\Lambda$ is 
\begin{equation}
    d\rho(t)=\sum_{n=1}^{\infty}
                \gamma_n\,\delta( t - \lambda_n) dt,
    \qquad \gamma_n=|\phi_n'(0)|^2>0.
    \label{eq:examples-potential-measure}
\end{equation}
Equivalently, $\gamma_n=(\int_0^\infty |v_n(s)|^2\,ds)^{-1}$
if the corresponding eigenfunction is normalized by
$v_n(0)=0$ and $v_n'(0)=1$.

The poles and weights in the measure are known to obey additional constraints. For example, let $V_R(s)$ be a potential that is equal to $\max_{s \le R}(V(s))$ for $s<R$ and infinity for $s > R$. Then we can take a one-parameter family $V_\tau(s)$ of potentials such that $V_0(s) = V(s)$, $V_1(s) = V_R(s)$ and $V_\tau(s)$ is non-decreasing with $\tau$. We then have
\begin{equation}
{d \over d \tau} \lambda_n = \langle \lambda_n | {d \over d \tau} V_{\tau} |\lambda_n \rangle \ge 0,
\end{equation}
so for any choice of $R$,
\begin{equation}
\lambda_n \le  \lambda_n(\tau = 1) = \left({\pi n \over R}\right)^2 + \max_{s < R} V(s) \; .
\end{equation}
Thus, we can conclude that $\lambda_n$ is smaller than the minimum over $R$ of the quantity on the right. In particular, the result for fixed $R$ shows that $\lambda_n$ can never grow faster than $C n^2$, which is attained for a potential that becomes infinite at some finite $s$. On the other hand, we expect that the spectrum can diverge arbitrarily slowly, since it should become continuous above $\lambda_0$ in a limit where the potential flattens out at $V = \lambda_0$. For a power law potential $V \propto s^\alpha$, this result leads to $\lambda_n \le c_\alpha n^{2 \alpha \over \alpha + 2}$. The same exponent follows from a WKB analysis of the asymptotic spectrum. See \cite{Simon1999Inverse,Teschl2014,Ramm2004} for additional restrictions on the spectrum and the weights $\gamma_n$, and \cite[Section~19, Theorem~19.1]{Remling2002} and
\cite[Chapter~2]{Levitan1987} for a more detailed discussion of spectral constraints.

\paragraph{Examples with continuous measures}

As a simple example of a perfectly reflecting system whose $\Lambda$ has a measure that is entirely absolutely continuous with support on the negative real axis, we can couple the lead to an infinite translation-invariant tight-binding chain whose energy band lives entirely at negative energies; this perfectly reflects since it cannot support positive energy excitations.

For a scattering problem with a purely singular continuous measure, we can couple the lead to a semi-infinite tight binding chain with position-dependent hopping-term coefficients; see \cite{KrugerSimon2015} for an example of a system with a Cantor-set spectrum. Related scattering studies of finite approximants to quasiperiodic systems with singular continuous spectra in the infinite-system limit can be found in
\cite{SteinbachOssipovKottosGeisel2000}.

\section{Multiple leads (or multiple polarizations)}
\label{sec:Many}

In this section, we generalize to the situation where we have a finite number $N$ of semi-infinite leads attached to a common central system. We still consider particle-conserving systems with a single incident particle. If the incident particle is confined to a single lead, it can return along
the same lead or be transmitted to any of the others, so the reflection amplitude
is replaced by an $N\times N$ scattering matrix. Our goal is to understand the general form of this. 

We take all leads to have the same free Hamiltonian $-d^2/dx^2$, with
$\hbar=2m=1$, and choose the coordinate on each lead to increase away from
the central system. The Hilbert space and boundary data are
\begin{equation}
\bigoplus_{j=1}^N L^2([0,\infty)) \oplus \mathcal{H}_c \cong
\left(L^2([0,\infty))\otimes\mathbb C^N \right) \oplus \mathcal{H}_c
\end{equation}
We can represent the state as 
\begin{equation}
\Psi = (\psi, \chi) 
\end{equation}
where $\psi$ has $N$-components describing the parts of the wavefunction on the $N$ leads and $\chi$ is the state of the central system. Exactly the same description arises if we consider a system with a single lead that supports a particle with $N$ degenerate internal states; all of our results below apply equally well to this case.

For a normalized
state, $\sum_{j=1}^N\int_0^\infty|\psi_j(x)|^2dx+\|\chi\|^2=1$.

\subsection{The general local self-adjoint coupling}

We would now like to understand the most general Hamiltonian $H$ and associated domain $D(H)$ with the following properties: 
\begin{enumerate}
    \item Linearity: $H:D(H)\to\mathcal H$ is a linear operator on a dense linear subspace $D(H) \subset \mathcal{H}$ 
    \item
    Self-adjointness:
    we require
    \begin{equation}
        D(H)=D(H^\dagger),\qquad H=H^\dagger.
    \end{equation}
    This ensures unitary time evolution and conservation of
    total probability in the leads and central system.
    \item Extension of a free particle system with local coupling: for any $ \psi \in H^2(0,\infty)\otimes\mathbb{C}^N$ with $\psi(0)=\psi'(0)=0$, we have 
    \begin{equation}
        (\psi,0)\in D(H),\qquad
        H(\psi,0)=(-\psi'',0)
        \label{eq:many-locality}
    \end{equation}
    This ensures that a state localized to the leads behaves as a free particle system and has no effect on the central system when the boundary value and derivative vanish.
\end{enumerate}
These are the defining properties of a {\it self-adjoint exit-space extension}~\cite{Naimark1943,Krein1946,Straus1954,DerkachHassiMalamudDeSnoo2009} of the minimal lead operator 
\begin{equation}
S_{\min}\varphi=-\varphi'',\qquad
D(S_{\min})=
\{\varphi\in H^2(0,\infty)\otimes\mathbb C^N:
\varphi(0)=\varphi'(0)=0\}.
\end{equation}
Later, we will separately impose the requirement that for any early-time incoming lead state, the probability
of finding the particle in the central system tends to zero for large times.

The assumed conditions immediately imply that for a general state $(\psi,\chi)$ in the domain of $H$, we have
\begin{equation}
\boxed{
H(\psi,\chi)=(-\psi'',\eta),\qquad
\psi\in H^2(0,\infty)\otimes\mathbb C^N,\quad
\eta\in\mathcal H_c.
}
\label{eq:many-domain}
\end{equation}
To see this, suppose $(\psi,\chi)\in D(H)$ and let $H(\psi,\chi)=(f,\eta)$. Property 3 and symmetry of $H$
give, for every $\varphi\in D(S_{\min})$,
\begin{align}
\langle\varphi,f\rangle
&=\langle(\varphi,0),H(\psi,\chi)\rangle \\
&=\langle H(\varphi,0),(\psi,\chi)\rangle \\
&=\langle S_{\min}\varphi,\psi\rangle.
\end{align}
By the definition of the adjoint (see Appendix \ref{sec:primer}), this means that
$\psi\in D(S_{\min}^\dagger)$ and
$f=S_{\min}^\dagger\psi$. As in the single-lead case,
\begin{equation}
D(S_{\min}^\dagger)=H^2(0,\infty)\otimes\mathbb C^N,
\qquad S_{\min}^\dagger\psi=-\psi'',
\end{equation}
so we have shown (\ref{eq:many-domain}).

To fully specify the action of the Hamiltonian, it remains to specify precisely the full domain and the central state output $\eta$. Taking
\begin{equation}
q = \psi(0) \qquad p = \psi'(0) \; ,
\end{equation}
it will be useful to define the space of allowed quadruples 
\begin{equation}
\mathcal{L} = \{ (\psi(0),\psi'(0),\chi,\eta) | (\psi,\chi) \in D(H), H(\psi,\chi) = (-\psi'',\eta)\}
\label{defL}
\end{equation}
which is a subspace of 
\begin{equation}
\mathcal{W} = \mathbb{C}^N \oplus \mathbb{C}^N \oplus \mathcal{H}_c \oplus \mathcal{H}_c \; .
\end{equation}
Our condition 3 together with linearity implies that any change in $\psi$ that doesn't affect $\psi(0)$ or $\psi'(0)$ has no effect on the central output state, so for a given $(\psi(0),\psi'(0),\chi)$, there can only be one $\eta$. This implies
\begin{equation}
 (0,0,0,\eta)\in\mathcal L\quad\Longrightarrow\quad\eta=0.
 \label{eq:many-unique}
\end{equation}
The uniqueness means that specifying $\mathcal{L}$ fully specifies both the domain and the action of $H$.

To constrain $\mathcal{L}$, we can start with the requirement of self-adjointness. The conditions for this can be expressed simply in terms of the form
\begin{equation}
 \begin{aligned}
 \Omega(X,\widetilde X) &\equiv
 q^\dagger\tilde p-p^\dagger\tilde q
   +\langle\chi,\tilde\eta\rangle-\langle\eta,\tilde\chi\rangle \; .
 \end{aligned}
 \label{eq:many-green}
\end{equation}
This arises naturally when imposing probability conservation, since a similar integration by parts calculation as in the single-lead case gives
\begin{equation}
{d \over dt} \langle \Psi | \Psi \rangle = -i\Omega(X,X)
\end{equation}
where $X$ is the data associated with $\Psi$.

For any pair of states $\Psi,\tilde{\Psi} \in D(H)$ with data $X,\tilde{X} \in \mathcal{W}$ we have
\begin{equation}
\langle\Psi,H\widetilde\Psi\rangle-\langle H\Psi,\widetilde\Psi\rangle = \Omega(X,\tilde{X})
\end{equation}
so self-adjointness of $H$ (which implies symmetry and ensures probability conservation) implies that $\Omega$ vanishes on $\mathcal{L}$. In fact, we will show the stronger condition
\begin{equation}
 \boxed{\mathcal L=\mathcal L^{\perp_\Omega},\qquad
 \mathcal L^{\perp_\Omega}
 =\{X:\Omega(X,Y)=0\text{ for all }Y\in\mathcal L\}}
 \label{eq:many-selfadjoint}
\end{equation}
and that subspaces satisfying this condition together with   (\ref{eq:many-unique}) are in one-to-one correspondence with Hamiltonians satisfying our three conditions above.

To prove the stronger condition, let $X=(q,p,\chi,\eta)\in\mathcal L^{\perp_\Omega}$, and choose $\psi \in H^2(0,\infty)\otimes\mathbb C^N$ such that $q = \psi(0)$ and $p = \psi'(0)$. Setting $\Psi=(\psi,\chi)$ we have that for every $\widetilde\Psi\in D(H)$,
\begin{equation}
\langle\Psi,H\widetilde\Psi\rangle
-\langle(-\psi'',\eta),\widetilde\Psi\rangle
=\Omega(X,\widetilde X)=0 ,
\end{equation}
where we have integrated by parts. By the definition of the adjoint and its domain (Appendix \ref{sec:primer}), this means that
\begin{equation}
\Psi\in D(H^\dagger),\qquad
H^\dagger\Psi=(-\psi'',\eta).
\end{equation}
Self-adjointness therefore implies that $\Psi\in D(H)$ with this
same output, so $X\in\mathcal L$. Thus,
$\mathcal L^{\perp_\Omega}\subseteq\mathcal L$. The reverse statement $\mathcal{L} \subseteq \mathcal L^{\perp_\Omega}$ is equivalent to $\Omega(X,Y) = 0$ for all $X,Y \in \mathcal{L}$ which we have already shown, so we have the result (\ref{eq:many-selfadjoint}).

Conversely, suppose $\mathcal{L} \subset \mathcal{W}$ is a linear subspace satisfying
(\ref{eq:many-unique}) and (\ref{eq:many-selfadjoint}).
Define
\begin{align}
D(H_{\mathcal L})
&=\bigl\{(\psi,\chi)\in
(H^2(0,\infty)\otimes\mathbb C^N)\oplus\mathcal H_c:
(\psi(0),\psi'(0),\chi,\eta)\in\mathcal L
\text{ for some }\eta\bigr\},\\
H_{\mathcal L}(\psi,\chi)&=(-\psi'',\eta).
\label{inverse}
\end{align}
The uniqueness condition ensures that $\eta$ is uniquely determined. Thus, we have a linear operator on a linear subspace $D(H_{\mathcal{L}}) \subset \mathcal{H}$. 

First, condition 3 is satisfied: (\ref{eq:many-locality}) requires that $(\psi, 0)$ with $\psi(0) = \psi'(0) = 0$ be in $D(H_{\mathcal{L}})$. This holds since $(0,0,0,0) \in \mathcal L$, i.e. we can take $\eta = 0$. Then $H_{\mathcal{L}}(\psi,0) = (- \psi'',\eta) = (-\psi'',0)$ so the other part of (\ref{eq:many-locality}) holds.

For condition 1, it remains to check that the domain $D(H_{\mathcal L})$ is dense in $\mathcal{H}$. This is equivalent to saying that the orthogonal complement of $D(H_{\mathcal L})$ in $\mathcal{H}$ vanishes.  Thus, suppose $(f,\xi)$ is
orthogonal to $D(H_{\mathcal L})$. Then it is orthogonal to $(\psi,0)$ for all $\psi \in D(S_{min})$. This requires $f=0$ since $D(S_{min})$ is dense in the lead Hilbert space $L^2(0,\infty) \otimes \mathbb{C}^N$. If $\chi$ is the central system state for any state in $\mathcal{L}$, we can choose a state $\Psi = (\psi,\chi) \in D(H_{\mathcal L})$. By our assumption, this is orthogonal to $(f, \xi) = (0, \xi)$, so 
\begin{equation}
0=\langle \xi | \chi \rangle = -\Omega((0,0,0,\xi),X_\Psi) \; .
\end{equation}
Since this holds for $\Psi$ giving an arbitrary state in $\mathcal{L}$, we conclude that $(0,0,0,\xi)\in\mathcal L^{\perp_\Omega}=\mathcal L$.
The uniqueness condition (\ref{eq:many-unique}) then implies $\xi=0$, so we have shown as required that the orthogonal complement of $D(H_\mathcal{L})$ vanishes. 

Finally, we demonstrate the self-adjointness property 2. First, $H_{\mathcal L}$ is symmetric because $\Omega$ vanishes on $\mathcal L$. Self adjointness then follows if we can show $D(H_\mathcal{L}^\dagger) \subseteq D(H_\mathcal{L})$ (the reverse inclusion is automatic for symmetric $H_\mathcal{L}$). Thus, consider any
$(\psi,\chi)\in D(H_{\mathcal L}^\dagger)$ and write
\begin{equation}
H_{\mathcal L}^\dagger(\psi,\chi)=(f,\eta).
\end{equation}
Since the adjoint identity (\ref{DefAdj}) must hold for $u = (\varphi,0)$ with $\varphi \in D(S_{min})$, we find that 
\begin{equation}
\psi\in H^2(0,\infty)\otimes\mathbb C^N,\qquad f=-\psi''.
\end{equation}
Requiring that  (\ref{DefAdj}) holds for any other state in $D(H_{\mathcal{L}})$ then gives
\begin{equation}
\Omega((\psi(0),\psi'(0),\chi,\eta),\widetilde X)=0
\qquad\text{for every }\widetilde X\in\mathcal L.
\end{equation}
The quadruple $(\psi(0),\psi'(0),\chi,\eta)$ therefore belongs to
$\mathcal L^{\perp_\Omega}=\mathcal L$, so
$(\psi,\chi)\in D(H_{\mathcal L})$.

We now have defined maps $(H,D(H)) \to \mathcal{L}$ and $\mathcal{L} \to (H,D(H))$. To show a one-to-one correspondence, we note that there is an explicit correspondence between elements of $\mathcal{L}$ and equivalence classes of elements of $D(H)$ such that the lead wavefunction differs only by an element of $D(S_{\min})$ for two states in an equivalence class. This correspondence fully determines the action of the Hamiltonian: for a state $(\psi,\chi)$ in the equivalence class corresponding to $(q,p,\chi,\eta)$, acting with the Hamiltonian gives $(-\psi'',\eta)$.

We can summarize the results of this section by the following proposition:
\begin{proposition}
For a fixed central Hilbert space $\mathcal H_c$,
Hamiltonians satisfying properties 1--3 are in one-to-one
correspondence with linear subspaces
$\mathcal L\subset\mathcal W$ satisfying
(\ref{eq:many-unique}) and (\ref{eq:many-selfadjoint}).
The subspace associated with a Hamiltonian is given
by~(\ref{defL}), and the inverse construction is given
by~(\ref{inverse}).
\end{proposition}

\subsubsection{A unitary parametrization}

We now show that subspaces $\mathcal L$ satisfying
(\ref{eq:many-selfadjoint}) admit an explicit parametrization
by unitary operators. 

To show this, we can make contact with a mathematical structure similar to that of phase space in classical mechanics. We will show that $\mathcal{W}$ together with $\Omega$ define a {\it Hermitian symplectic space} and $\mathcal{L}$ satisfying $\mathcal{L} = \mathcal{L}^{\perp_\Omega}$ is a {\it Lagrangian} subspace~\cite{KostrykinSchrader1999,Harmer2000,BoossBavnbekZhu2013}.

To define these, write
\begin{equation}
a=\begin{pmatrix}q\\\chi\end{pmatrix},
\qquad
b=\begin{pmatrix}p\\\eta\end{pmatrix},
\qquad
\mathcal E=\mathbb C^N\oplus\mathcal H_c.
\end{equation}
Thus $\mathcal W$ can be identified with
$\mathcal E\oplus\mathcal E$, and its elements written as
$X=(a,b)$. In these variables, the boundary form becomes
\begin{equation}
\Omega(X,\widetilde X)
=
\langle a,\widetilde b\rangle
-
\langle b,\widetilde a\rangle.
\end{equation}
This satisfies
\begin{equation}
\Omega(Y,X)=-\overline{\Omega(X,Y)},
\end{equation}
the defining property of a \emph{skew-Hermitian} form.

The form is also nondegenerate: if $\Omega(X,Y)=0$
for every $Y\in\mathcal W$, then $X=0$. These properties
give $(\mathcal W,\Omega)$ the structure of a
\emph{Hermitian symplectic space}. More explicitly,
\begin{equation}
\Omega(X,Y)=\langle X,JY\rangle,
\qquad
J(a,b)=(b,-a),
\end{equation}
where
\begin{equation}
J^\dagger=-J,\qquad J^2=-I.
\end{equation}
Since $J$ is bounded and invertible, this is a
\emph{strong} Hermitian symplectic structure, a property
that matters when $\mathcal H_c$ is infinite-dimensional.

A subspace on which $\Omega$ vanishes is called
\emph{isotropic} while a subspace satisfying the stronger condition
\begin{equation}
\mathcal L=\mathcal L^{\perp_\Omega}.
\end{equation}
is called
\emph{Lagrangian}.

We can now make use of a general theorem characterizing Lagrangian subspaces of a Hermitian symplectic space
\cite[Lemma~2(ii)]{BoossBavnbekZhu2013}.
In our notation, the theorem gives the following result:
\begin{proposition}
A linear subspace $\mathcal L\subset\mathcal W$ satisfies
$\mathcal L=\mathcal L^{\perp_\Omega}$ if and only if
there is a unitary operator $U$ on $\mathcal E$ such that
$\mathcal L$ is the set of quadruples $(q,p,\chi,\eta)$ of the form
\begin{equation}
\begin{pmatrix}q\\\chi\end{pmatrix}
=\frac12(I_{\mathcal E}+U)v_+,
\qquad
\begin{pmatrix}p\\\eta\end{pmatrix}
=\frac1{2i}(I_{\mathcal E}-U)v_+,
\qquad v_+\in\mathcal E.
\label{eq:many-unitary-param}
\end{equation}
Equivalently, $\mathcal L$ is the space of solutions to
\begin{equation}
\begin{pmatrix}q-ip\\\chi-i\eta\end{pmatrix}
=
U\begin{pmatrix}q+ip\\\chi+i\eta\end{pmatrix}.
\label{eq:many-unitary-law}
\end{equation}
The operator $U$ is uniquely determined by $\mathcal L$, and each element
of $\mathcal L$ corresponds to exactly one $v_+$.
\end{proposition}
To see that (\ref{eq:many-unitary-param}) is the space of solutions to (\ref{eq:many-unitary-law}),  note that 
\begin{equation}
\begin{pmatrix}
    q \cr \chi 
\end{pmatrix} = {1 \over 2} (v_+ + v_-) \qquad \begin{pmatrix}
     p \cr  \eta
\end{pmatrix} =  {1 \over 2i}(v_+ - v_-) \qquad \qquad v_\pm = \begin{pmatrix}
    q \cr \chi 
\end{pmatrix} \pm i\begin{pmatrix}
     p \cr  \eta
\end{pmatrix}
\end{equation}
and relation (\ref{eq:many-unitary-law}) gives $v_-=Uv_+$.

For a finite-dimensional boundary space, this is a known parametrization of self-adjoint boundary conditions by a unitary matrix~\cite{Harmer2000,AsoreyIbortMarmo2005}.
In terms of the unitary $U$, the uniqueness condition (\ref{eq:many-unique}) becomes
\begin{equation}
 (\identity+U) 
\begin{pmatrix}
0\\
\eta
\end{pmatrix} = 0 \implies \eta = 0
 \label{eq:many-admissibility}
\end{equation}
Equivalently, 
\begin{equation}
\ker(I_{\mathcal E}+U)
\cap
\bigl(\{0\}\oplus\mathcal H_c\bigr)
=
\{0\}.
\label{eq:many-unitary-unique}
\end{equation}

\subsection{Eliminating the central system}

In the single-lead case, the effects of the central system for particle scattering were completely captured by the function $\Lambda(z)$ giving an energy-dependent boundary condition
\begin{equation}
p+\Lambda(k^2)q=0.
\end{equation}
In this section, we will obtain the corresponding characterization in the case of multiple leads, which will be a matrix function $\Lambda(z)$.

For multiple leads, a general scattering state with energy $k^2$ takes the form
\begin{equation}
\psi(x) =  \mathcal{I} e^{-i k x} + \mathcal{R}(k) e^{i k x}
\label{scattering}
\end{equation}
where $\mathcal{I},\mathcal{R}(k) \in \mathbb{C}^N$ and we would like to determine the $S$-matrix giving the relation
\begin{equation}
\mathcal{R}(k) = S(k)\mathcal{I} \; .
\label{Smatrix}
\end{equation}
Here, allowing $\mathcal{I}$ to be a general vector gives the possibility of an incoming state that is a superposition of particles on different leads. In the interpretation with a single lead and multiple polarizations, this is just a general polarization.

The time-independent Schr\"odinger equation holds automatically for the lead part of the wavefunction in the scattering ansatz. The central system part gives
\begin{equation}
    \eta= z \chi \; .
    \label{SEcentral}
\end{equation}
for $z = k^2$. Below, it will be useful to generalize to $z$ with a positive imaginary part. 

Based on the decomposition
$\mathcal E=\mathbb C^N\oplus\mathcal H_c$, we can write the unitary operator $U$ in blocks corresponding to the two components as
\begin{equation}
U=
\begin{pmatrix}
U_{\ell\ell}&U_{\ell c}\\
U_{c\ell}&U_{cc}
\end{pmatrix}.
\end{equation}
Now, making use of (\ref{SEcentral}), we can rewrite (\ref{eq:many-unitary-law}) as 
\begin{align}
q-ip
&=U_{\ell\ell}(q+ip)+(1+iz)U_{\ell c}\chi,\\
(1-iz)\chi
&=U_{c\ell}(q+ip)+(1+iz)U_{cc}\chi.
\label{Ueqns}
\end{align}
The second equation determines the central state from
the lead boundary data.

Solving for $\chi$ using the second equation and plugging in to the first equation gives
\begin{equation}
    \chi = {1 \over (1-iz) } (\identity-\zeta(z) U_{cc})^{-1}U_{c\ell} (q + i p)
    \label{effcentral}
\end{equation}
and
\begin{equation}
(1-F(z)) q =i(1 + F(z))p,
\qquad
F(z)=U_{\ell\ell}
+\zeta U_{\ell c}
(\identity-\zeta(z) U_{cc})^{-1}U_{c\ell} \qquad \zeta(z) = {1 + iz \over 1 - i z}.
\label{eq:many-transfer}
\end{equation}
For $\text{Im}(z) > 0$, the matrix inverse appearing in the formula exists since $|\zeta(z)|<1$ and unitarity implies $\|U_{cc}\|\leq1$.\footnote{
For every $\chi\in\mathcal H_c$, unitarity gives
$\|U_{cc}\chi\|^2
=\|\chi\|^2-\|U_{\ell c}\chi\|^2
\leq\|\chi\|^2$.} Thus, to make all of the formulae well-defined, we will consider $z = k^2 + i \epsilon$ and take $\epsilon \downarrow 0$ at the end when calculating physical quantities. Equation (\ref{eq:many-transfer}) gives an effective energy-dependent boundary condition that completely captures the physics of central system as it pertains to the physics of a particle on the leads. For the scattering ansatz (\ref{scattering}), we have $q = \mathcal{I} + \mathcal{R}$ and $p = -ik \mathcal{I} + i k \mathcal{R}$ so a general expression for the scattering matrix is (\ref{Smatrix}) is 
\begin{equation}
\boxed{S(k)=\bigl[(k+1)\identity+(k-1)F_+(k^2)\bigr]^{-1}
                 \bigl[(k-1)\identity+(k+1)F_+(k^2)\bigr].}
 \label{eq:many-S-transfer}
\end{equation}
where $F_+(k^2) \equiv \lim_{\epsilon \downarrow 0}F(k^2 + i \epsilon)$. When there is no central system, $F$ is a constant unitary matrix and (\ref{eq:many-S-transfer}) reduces to the scattering matrix of a star graph with a general self-adjoint vertex condition~\cite{KostrykinSchrader1999,Harmer2000}.

The matrix $F(z):\mathbb{C}^N \to \mathbb{C}^N$ is analytic in the upper half-plane. Whenever $\identity+F(z)$ is invertible, we can rearrange
(\ref{eq:many-transfer}) into the same form as in the
single-lead problem:
\begin{equation}
p+\Lambda(z)q=0,
\qquad
\Lambda(z)=
i(\identity+F(z))^{-1}(\identity-F(z)).
\label{eq:many-Lambda}
\end{equation}
so that
\begin{equation}
 \boxed{S(k)=(ik\identity+\Lambda_+(k^2))^{-1}
              (ik\identity-\Lambda_+(k^2)).}
 \label{eq:many-S}
\end{equation}

From $(p + \Lambda(z) q) = 0$, the probability conservation identity 
\begin{equation}
0 = \Omega(X,X) = q^\dagger p - p^\dagger q + (z - \bar{z})|\chi|^2
\end{equation}
gives
\begin{equation}
q^\dagger\operatorname{Im}\Lambda(z)\,q
=
(\operatorname{Im}z)\|\chi\|^2\geq0,
\qquad
\operatorname{Im}\Lambda
\equiv\frac{\Lambda-\Lambda^\dagger}{2i}.
\label{eq:many-HN-positive}
\end{equation}
Thus $\Lambda(z)$ is analytic in the upper half-plane
and has positive semidefinite imaginary part: these are the defining characteriztics of a 
matrix-valued Herglotz--Nevanlinna function~\cite{GesztesyTsekanovskii2000}.

The case where $(1 + F(z))$ is not invertible is the generalization of the $\Lambda = \infty$ case in the single-lead situation. Here, $F(z)$ has an eigenvalue -1, so $F(z) v = -v$ for $V$ in some subspace $\mathcal{D} \subset \mathbb{C}^N$. We will now show that this subspace is independent of $z$, and corresponds to a space of linear combinations of the leads for which the incoming particle has a Dirichlet boundary condition $q=0$.

Suppose that $F(z_0)v=-v$ for some
$\operatorname{Im}z_0>0$. The relation
(\ref{eq:many-transfer}) is then satisfied by $q=0$, $p=v$
with $\chi$ determined by (\ref{effcentral}).
For the corresponding allowed quadruple
$X=(0,v,\chi,z_0\chi)$, we have
\begin{equation}
0=\Omega(X,X)
=(z_0-\bar z_0)\|\chi\|^2.
\end{equation}
Since $\operatorname{Im}z_0>0$, this forces $\chi=0$,
and hence also $\eta=0$. Substituting these data into
the original unitary coupling law gives
\begin{equation}
U\begin{pmatrix}v\\0\end{pmatrix}
=
-\begin{pmatrix}v\\0\end{pmatrix} , 
\end{equation}
which does not depend on $z$. In fact any $v$ satisfying this equation has eigenvalue $-1$ for $F(z)$ at any $z$. For any $v$ satisfying this, the  quadruple $(0,v,0,0)$ satisfies (\ref{Ueqns}) and thus $F(z)v=-v$ for any $z$ in the upper half-plane. Thus
\begin{equation}
\mathcal D
=
\ker(\identity+F(z))
=
\left\{
v\in\mathbb C^N:
U \begin{pmatrix}v\\0\end{pmatrix} = - \begin{pmatrix}v\\0\end{pmatrix} 
\right\}
\end{equation}
is a fixed subspace.

Writing $\mathcal E=\mathcal D\oplus\mathcal D^\perp\oplus\mathcal H_c$ we then have
\begin{equation}
U=
\begin{pmatrix}
-\identity_{\mathcal D}&0&0\\
0&A&B\\
0&C&U_{cc}
\end{pmatrix}
\end{equation}
and substituting into
(\ref{eq:many-transfer}) gives
\begin{equation}
F(z)=
\begin{pmatrix}
-\identity_{\mathcal D}&0\\
0&F_\perp(z)
\end{pmatrix},
\qquad
F_\perp(z)=A+\zeta B(\identity-\zeta U_{cc})^{-1}C.
\end{equation}
Making use of this form in (\ref{eq:many-transfer}), we find that after splitting $q$ and $p$ into their components in $\mathcal{D}$ and $\mathcal{D}^\perp$ we
have that the effective boundary conditions for the lead variables become
\begin{equation}
q_{\mathcal D}=0,
\qquad
p_{\mathcal D^\perp}
+\Lambda(z) q_{\mathcal D^\perp}=0,
\end{equation}
where $\Lambda(z)$ is related to $F_\perp$ as in (\ref{eq:many-Lambda}). It is thus an analytic matrix-valued
Herglotz--Nevanlinna function on $\mathcal D^\perp$. In this general case, the $S$ matrix (\ref{eq:many-S-transfer}) becomes block diagonal, equal to $-1$ on the subspace $\mathcal{D}$ and given by \ref{eq:many-S} on the orthogonal subspace.

\paragraph{General representation of $\Lambda$.}
A general matrix Herglotz--Nevanlinna function can be represented as \cite{GesztesyTsekanovskii2000}
\begin{equation}
\boxed{
\Lambda(z)=A_0+B_0z+
\int_{\mathbb R}
\left(\frac{1}{t-z}-\frac{t}{1+t^2}\right)d\Sigma(t),
\qquad
A_0=A_0^\dagger,\quad B_0\geq0.
}
\label{eq:many-HN-representation}
\end{equation}
Here, $B_0 \ge 0$ means that $v^\dagger B_0 v \ge 0$ for every $v$. The measure $d \Sigma$ is a positive matrix-valued measure satisfying
\begin{equation}
\int_{\mathbb R}\frac{\operatorname{tr}d\Sigma(t)}{1+t^2}
<\infty,
\end{equation}
where positivity means that $v^\dagger d\Sigma(t)v$ is a positive
measure for every $v$. 

Conversely, every matrix Herglotz--Nevanlinna function of
this form, together with any fixed Dirichlet subspace,
can be realized by a local self-adjoint Hamiltonian
after allowing a suitable central Hilbert space
\cite[Theorem~7.1]{DerkachHassiMalamudDeSnoo2009}.
Thus the representation above precisely characterizes the scattering behavior from all possible central systems. 

As for the scalar Herglotz-Nevanlinna functions, the limit $\Lambda_+(E)=\lim_{\epsilon\downarrow0}
\Lambda(E+i\epsilon)$ exists outside a measure zero set of energies \cite{GesztesyTsekanovskii2000} and this is enough to determine the scattering behavior of general wavepackets.

\subsection{Conditions for a unitary S-matrix}

As for the single-lead case, we can ask under what conditions a particle that is incoming at asymptotically early times will end up moving outward on the leads with probability 1; this is equivalent to the unitarity of the S-matrix $S(k)$. The unitarity is automatic for the subspace $\mathcal{D}$, so we will ignore these directions in the present discussion.

Defining 
$V_E=\operatorname{Im}\Lambda_+(E) = (\Lambda_+(E) - \Lambda^\dagger_+(E))/(2i) \geq0$, equation (\ref{eq:many-S}) implies
\begin{equation}
\identity-S(k)^\dagger S(k)
       =4k\,((ik\identity+\Lambda_+(k^2))^{-1})^\dagger V_{k^2}(ik\identity+\Lambda_+(k^2))^{-1}\geq0 ,
 \label{eq:many-flux-deficit}
\end{equation}
so unitarity at an energy $E$ requires $V_E=0$ at that energy. If $W(E)dE$ represents the absolutely continuous part of the measure $d \Sigma$ in the general representation $\Lambda$, we can say that away from a measure zero set,
\begin{equation}
 V_E = \operatorname{Im}\Lambda_+(E)=\pi W(E) \; .
 \label{eq:many-density}
\end{equation}
We therefore obtain the
multilead counterpart of (\ref{eq:perfect-reflection-criterion}):
\begin{equation}
 \boxed{S(k)^\dagger S(k)=\identity\ \text{for almost every }k>0
 \quad\Longleftrightarrow\quad
 d \Sigma_{\rm ac}\big|_{(0,\infty)}=0.}
 \label{eq:many-unitarity-criterion}
\end{equation}
The condition that $S^\dagger S = 1$ away from a measure zero set of positive $k$ ensures perfect return to the leads for any wavepacket that is incoming for asymptotically early times.

\subsection{Examples and connection to the single-lead case}

We conclude by giving examples that connect back to the
special cases considered for a single lead.

\paragraph{Coupling through the wavefunction value.}
In the general construction, the Hamiltonian domain and
action were specified by
\begin{equation}
a=\begin{pmatrix}q\\\chi\end{pmatrix},
\qquad
b=\begin{pmatrix}p\\\eta\end{pmatrix},
\qquad
a-ib=U(a+ib).
\end{equation}
When $I_{\mathcal E}+U$ is invertible, the coupling law
can be written as
\begin{equation}
\begin{pmatrix}p\\\eta\end{pmatrix}
=
\mathsf M\begin{pmatrix}q\\\chi\end{pmatrix},
\qquad
\mathsf M=-i(I_{\mathcal E}-U)(I_{\mathcal E}+U)^{-1},
\end{equation}
where the two components specify the boundary condition
and the central component of the Hamiltonian output.

Unitarity of $U$ implies that $\mathsf M$ is bounded and
self-adjoint, so we can write
\begin{equation}
\mathsf M=
\begin{pmatrix}
A&G^\dagger\\
G&K
\end{pmatrix},
\qquad A=A^\dagger,\quad K=K^\dagger.
\end{equation}
This gives
\begin{equation}
\psi'(0)=A\psi(0)+G^\dagger\chi,
\qquad
H(\psi,\chi)=(-\psi'',G\psi(0)+K\chi),
\end{equation}
which directly generalizes (\ref{Bnonzero}).
Eliminating the central state gives
\begin{equation}
\Lambda(z)=-A+G^\dagger(K-z)^{-1}G.
\label{eq:many-example-resolvent}
\end{equation}
In the representation (\ref{eq:many-HN-representation}),
this has $B_0=0$ and finite total measure:
\begin{equation}
d\Sigma(t)=G^\dagger dP_{K}(t)G,
\qquad
\Sigma(\mathbb R)=G^\dagger G,
\end{equation}
where $P_K$ is the projection-valued spectral measure of $K$.
For a finite-dimensional central system, this measure
is purely atomic with support on finitely many points.

The same coupling formulas also apply to an unbounded
self-adjoint $K$, with $\chi\in D(K)$ and bounded $G$.
In that case, $I_{\mathcal E}+U$ is injective but its
range is $\mathbb C^N\oplus D(K)$, rather than all of
$\mathcal E$.

\paragraph{Coupling through the derivative.}
To obtain the counterpart of (\ref{Anonzero}), where the
boundary condition determines $\psi(0)$ in terms of
$\psi'(0)$ and $\chi$, define
\begin{equation}
R=
\begin{pmatrix}
-iI_N&0\\
0&I_{\mathcal H_c}
\end{pmatrix},
\qquad
\hat U=RUR,
\qquad
\hat a=\begin{pmatrix}-p\\\chi\end{pmatrix},
\qquad
\hat b=\begin{pmatrix}q\\\eta\end{pmatrix}.
\end{equation}
Since
\begin{equation}
\hat a-i\hat b=R(a-ib),
\qquad
\hat a+i\hat b=R^\dagger(a+ib),
\end{equation}
the general coupling law becomes
\begin{equation}
\hat a-i\hat b=\hat U(\hat a+i\hat b),
\end{equation}
with $\hat U$ unitary.

When $I_{\mathcal E}+\hat U$ is invertible, we obtain
\begin{equation}
\begin{pmatrix}q\\\eta\end{pmatrix}
=
\hat{\mathsf M}\begin{pmatrix}-p\\\chi\end{pmatrix},
\qquad
\hat{\mathsf M}
=-i(I_{\mathcal E}-\hat U)(I_{\mathcal E}+\hat U)^{-1}.
\end{equation}
Writing the bounded self-adjoint operator
$\hat{\mathsf M}$ as
\begin{equation}
\hat{\mathsf M}=
\begin{pmatrix}
-A&-W^\dagger\\
-W&K_0
\end{pmatrix},
\qquad A=A^\dagger,\quad K_0=K_0^\dagger,
\end{equation}
gives
\begin{equation}
\psi(0)=A\psi'(0)-W^\dagger\chi,
\qquad
H(\psi,\chi)=(-\psi'',W\psi'(0)+K_0\chi),
\end{equation}
generalizing (\ref{Anonzero}).
As above, these coupling formulas also extend to
unbounded self-adjoint $K_0$, with $\chi\in D(K_0)$
and bounded $W$.

Eliminating the central state gives
\begin{equation}
q=M(z)p,
\qquad
M(z)=A+W^\dagger(K_0-z)^{-1}W,
\end{equation}
and therefore
\begin{equation}
\Lambda(z)=-M(z)^{-1}
\end{equation}
whenever $M(z)$ is invertible. This generalizes
(\ref{Lambda2}).

In particular, if $A=0$ and $W$ is injective, then
$M(z)$ is invertible throughout the upper half-plane,
and the linear coefficient in
(\ref{eq:many-HN-representation}) is
\begin{equation}
B_0=(W^\dagger W)^{-1}>0.
\end{equation}
If $W$ has a kernel, its kernel instead gives Dirichlet
channels, and the same formula applies after restriction
to $(\ker W)^\perp$.

\paragraph{Central state determining both boundary values.}
For the systems of Proposition 1 (Section~\ref{sec:internal-boundary-couplings}) $\mathcal L$ takes the form
\begin{equation}
\mathcal L=\{(G_0\chi,\,G_1\chi,\,\chi,\,T\chi):\chi\in D(T)\}.
\end{equation}
Using the parameterization (\ref{eq:many-unitary-param}) we can write
\begin{equation}
\begin{pmatrix}
    G_0 \chi \cr \chi 
\end{pmatrix} =\frac12(I_{\mathcal E}+U)v_+ \qquad \qquad \begin{pmatrix}
     G_1 \chi \cr  T \chi
\end{pmatrix} =\frac1{2i}(I_{\mathcal E}-U)v_+
\end{equation}
Letting $P_c$ denote the projection from $\mathcal{E}$ to the central Hilbert space, we have
\begin{equation}
\chi = {1 \over 2} P_c (I_{\mathcal E}+U)v_+
\end{equation}
Proposition 3 says that each element of $\mathcal{L}$ corresponds to exactly one $v_+$, and in this case, $\chi$ completely determines the element of $\mathcal{L}$, so the systems of Proposition 1 are those for which $P_c(I_{\mathcal E}+U)$ is injective, with range $D(T)$. This implies that $I_{\mathcal E}+U$ is also injective, but in contrast to the fist example, it is not invertible: its range is $\{(G_0\chi,\chi):\chi\in D(T)\}$ which contains no vector of the form $(q,0)$ with $q\neq0$.

\section{A discrete scattering model}

In this section, we introduce a discrete scattering model where both the leads and the central system are replaced by coupled oscillators and show that by defining limits of such a model, all possible one-dimensional scattering systems as described in the previous sections can be obtained.

\subsection{Model definition}

We begin in this section by defining the discrete model that we will consider. The full model describes an infinite collection of bosonic or fermionic oscillators with 
creation and annihilation operators where $c_i$ and $c_i^\dagger$ for the $i$th site satisfy (anti)commutation relations 
\begin{equation}
[c_n, c_m^\dagger]_{\pm} = \delta_{nm} \; .
\end{equation}
The full Hamiltonian will have only terms of the form $c^\dagger_i c_j$, so that it commutes with the number operator $\mathcal{N} = \sum_i c^\dagger_i c_i$ and conserves particles. We will always consider only the one-particle sector, so the distinction between bosons and fermions is not relevant.\footnote{In this sector, the model is a version of the Friedrichs~\cite{Friedrichs1948} or Fano--Anderson~\cite{Fano1961,Anderson1961} model of discrete levels coupled to a continuum.}

\paragraph{Discrete leads}

In order to model the leads, we consider a 1D chain of oscillators with Hamiltonian
\be
\label{}
H_0 = \sum_{r} \sum_n B_r (c^\dagger_{n} c_{n-r} + c^\dagger_{n-r} c_n) \; .
\ee 

For an infinite chain, we have eigenstates
\be
|k \rangle = \sum_{n} e^{i k n} c^\dagger_n |0 \rangle
\ee
with energy
\be
E_{k} = \sum_{n} 2 B_n \cos(nk) \; .
\ee
The momenta $k$ have a $2 \pi$ periodicity, and by choosing $B_n$ we can get an arbitrary dispersion relation that is even in $k$ and respects this periodicity. For our goal of reproducing 1D scattering for particles with a standard non-relativistic dispersion relation, it will be sufficient to restrict to nearest neighbor interactions $r \le 1$. In this case,
\be
E_{k} =  2 B_0 + 2 B_1 \cos(k) \; .
\ee
We can obtain the standard non-relativistic dispersion relation $E \approx M + p^2/(2M)$ with physical momentum $p = k/a$ for small $k$ by choosing
\be
B_1 = \frac{-1}{2 M a^2} \qquad B_0 = \frac{M}{2} + \frac{1}{2 M a^2} \; ,
\ee
where $a$ is interpreted as the physical distance between the sites and $M$ is the particle mass.   

To simplify things, we can take $B_0=0$ and $B_1 = -1$ so that we have minimum energy at $k=0$ and energy $\Delta E \approx k^2$ for $|k| \ll 1$ relative to the minimum energy. General values of $B_0$ and $B_1$ can be restored by an overall scaling of the Hamiltonian by $-B_1$ and an addition of the particle number operator with coefficient $2B_0$.

For our model, we will consider $N$ semi-infinite chains with sites labeled as $n=-1,-2,\dots$. These will be coupled to a central system.

\paragraph{Central system}

Our central system will also be described by a set of coupled oscillators. We take $M$ oscillators coupled via the Hamiltonian
\be
H_c = \sum_{i,j=1}^M g_{ij} c^\dagger_i c_j 
\ee
where $g_{ij} = g_{ji}^*$ so that $H_c$ is Hermitian.

To this system, we attach $N$ semi-infinite chains as above with
\be
H_a = - \sum_{n < 0} \left[ (c^{(a)}_{n})^\dagger c^{(a)}_{n-1} + (c^{(a)}_{n-1})^\dagger c^{(a)}_{n}\right] 
\ee
for $a = 1 \dots N$. 

The endpoint of each chain ($n = -1$) may couple to any of the initial $M$ sites. The coupling Hamiltonian for the $a$th chain is
\be
H^{\rm cpl}_a = -
\sum_{i=1}^M 
\left(
\lambda_{i}^{(a)}\,
c_i^\dagger c_{-1}^{(a)}
+
(\lambda_{i}^{(a)})^*
(c_{-1}^{(a)})^\dagger c_i
\right) \; .
\ee

\paragraph{Single particle scattering states}

We would like to consider scattering states of this system. We start from a general incoming state 
\be
|\Psi (k) \rangle = \sum_a {\cal I}_a \sum_{n < 0} e^{i n k} (c^{(a)}_{n})^\dagger |0 \rangle
\ee
where ${\cal I}_a$ are complex parameters encoding the amplitude and phase for the component of the state where the particle enters along the $a$th chain. To this, we add a central-system contribution and a purely outgoing part on the leads
\be
| \Psi (k) \rangle = \sum_a {\cal I}_a \sum_{n < 0} e^{i n k} (c^{(a)}_{n})^\dagger |0 \rangle + \sum_a R_a \sum_{n < 0}  e^{-i n k}(c^{(a)}_{n})^\dagger |0 \rangle   + \sum_i \beta_i c^\dagger_i | 0 \rangle \; ,
\ee
where the complex parameters $R_a$ and the parameters $\beta_i$ should be determined in terms of $g_{ij}$, $k$, ${\cal I}_a$ and $\lambda_i^{(a)}$ by imposing the Schr\"odinger equation
\be
H | \Psi(k) \rangle = -(e^{ik} + e^{-ik}) |\Psi(k) \rangle \equiv E_k |\Psi(k) \rangle \; .
\label{SE}
\ee
The probability that the particle will exit on the $a$th chain is $|R_a|^2$, assuming the normalization condition
\begin{equation}
\sum_a |{\cal I}_a|^2 = 1
\end{equation}
for the incoming state. As for the multi-lead continuum scattering, the model gives rise to an $S$ matrix defined by
\begin{equation}
R(k) = S(k) \mathcal{I} \;.
\end{equation}

\subsection{Solving for the reflection amplitudes}

We now solve for $R_a$ and $\beta_i$ in terms of the input parameters by enforcing that the Schr\"odinger equation holds for its components corresponding to single-particle states at sites $n < -1, n = -1$ on the leads, and at the $M$ central sites.

For the $n<-1$ components of the Schr\"odinger equation on each lead, only the chain Hamiltonian $H_a$ contributes, and the equation reduces to
\be
E_k \left( {\cal I}_a e^{ink} + R_a e^{-ink} \right)
=
-\left( {\cal I}_a e^{i(n+1)k} + R_a e^{-i(n+1)k} \right)
-\left( {\cal I}_a e^{i(n-1)k} + R_a e^{-i(n-1)k} \right) 
\ee
which is automatically satisfied provided that
\be
E_k = -(e^{ik}+e^{-ik}) = -2 \cos k \; .
\ee

For $n = -1$, the Schr\"odinger equation receives contributions from both the chain Hamiltonian $H_a$ and from the coupling term $H^{\rm cpl}_a$. This gives
\be
E_k \left( {\cal I}_a e^{-ik} + R_a e^{ik}\right) = -\left( {\cal I}_a e^{-2ik} + R_a e^{2ik} \right) - \sum_{i = 1}^M (\lambda_i^{(a)})^*\beta_i  \; .
\ee

Substituting $E_k = -(e^{ik} + e^{-ik})$ and simplifying, we find
\be
{\cal I}_a + R_a = \sum_i (\lambda_i^{(a)})^*\beta_i \; .
\ee

We now consider the central $M$ sites, where $H_a^{\text{cpl}}$ and $H_c$ contribute to the eigenvalue equation. This gives
\be
E_k\beta_i = -\sum_{a=1}^N\lambda_i^{(a)}\left( {\cal I}_ae^{-ik} + R_ae^{ik} \right) + \sum_{j = 1}^Mg_{ij}\beta_j \; .
\ee

We organize the equations in matrix form, defining the vectors
\be
\boldsymbol{\beta} =
\begin{pmatrix}
\beta_1\\
\beta_2\\
\vdots\\
\beta_M
\end{pmatrix} \;, \qquad
\mathbf{I} =
\begin{pmatrix}
\mathcal{I}_1\\
\mathcal{I}_2\\
\vdots\\
\mathcal{I}_N
\end{pmatrix} \;, \qquad
\mathbf{R} =
\begin{pmatrix}
R_1\\
R_2\\
\vdots\\
R_N
\end{pmatrix} \;.
\ee
We also introduce the $M \times M$ (Hermitian) coupling matrix $G_{ij}=g_{ij}$, and the $M \times N$ coupling matrix $\mathcal{C}_{ia} = \lambda_i^{(a)}$. Explicitly,
\be
\mathcal{C} =
\begin{pmatrix}
\lambda_1^{(1)} & \lambda_1^{(2)} & \cdots & \lambda_1^{(N)} \\
\lambda_2^{(1)} & \lambda_2^{(2)} & \cdots & \lambda_2^{(N)} \\
\vdots & \vdots & \ddots & \vdots \\
\lambda_M^{(1)} & \lambda_M^{(2)} & \cdots & \lambda_M^{(N)}
\end{pmatrix} \; .
\ee
The $n = -1$ equation then becomes
\be
\mathbf{R} =  \mathcal{C}^\dagger \boldsymbol{\beta} - \mathbf{I} \;,
\ee
and the equation for the $M$ sites is
\be
E_k\boldsymbol{\beta} = -\mathcal{C}(e^{-ik}\mathbf I + e^{ik}\mathbf R) + G\boldsymbol{\beta} \;.
\ee
Substituting the expression for $\mathbf{R}$ and solving for $\boldsymbol{\beta}$, we find
\be
\boldsymbol{\beta} = 2i\sin(k)\left(E_k\identity_M - G + e^{ik}\mathcal{C}\mathcal{C}^\dagger\right)^{-1}\mathcal{C}\mathbf{I} \; .
\ee
Substituting back into the expression for $\mathbf{R}$, we obtain
\be
\mathbf{R} = -\mathbf{I} + 2i\sin(k)\mathcal{C}^\dagger\left(E_k\identity_M - G + e^{ik}\mathcal{C}\mathcal{C}^\dagger\right)^{-1}\mathcal{C}\mathbf{I} \;.
\ee
We can write this as 
\be
\mathbf{R} = S\mathbf{I} \;,
\ee
where the scattering matrix $S$ is
\be
S = -\identity_N + 2i\sin(k)\mathcal{C}^\dagger\left(E_k\identity_M - G + e^{ik}\mathcal{C}\mathcal{C}^\dagger\right)^{-1}\mathcal{C} \; .
\ee

From $S$, we can find the transmission and reflection probabilities. If a particle is incident solely along the $a$th chain, then $\mathbf{I}$ is a unit vector with $1$ in the $a$th entry and $0$ elsewhere. In this case, the outgoing amplitude vector $\mathbf{R}$ simplifies to the $a$th column of $S$, meaning $R_b = S_{ba}$. The probability of transmission along chain $b \neq a$ is $T_{a\rightarrow b} = |R_b|^2 =  |S_{ba}|^2$, while the probability of reflection back along the $a$th chain is $R_{a\rightarrow a} = |R_a|^2 =  |S_{aa}|^2$.

\subsubsection{Spectral representation of the $S$ matrix}

We would now like to rewrite the expression for $S$ in terms of the eigenvalues of $G$. Here $\mathcal{C}$ without an energy argument denotes the $M\times N$ coupling matrix introduced above. We start by using the Woodbury matrix identity
\be
(A + UCV)^{-1} = A^{-1} - A^{-1}U(C^{-1} + VA^{-1}U)^{-1}VA^{-1} \; .
\ee
Setting $A = E_k\identity_M - G$, $C = e^{ik}\identity_N$, $U = \mathcal{C}$, and $V = \mathcal{C}^\dagger$, we find that
\be
(E_k\identity_M - G + e^{ik}\mathcal{C}\mathcal{C}^\dagger)^{-1} = A^{-1} - A^{-1}\mathcal{C}(e^{-ik}\identity_N + \mathcal{C}^\dagger A^{-1}\mathcal{C})^{-1}\mathcal{C}^\dagger A^{-1} \; .
\ee

We define
\be
X(k) = \mathcal{C}^\dagger A^{-1} \mathcal{C} = \mathcal{C}^\dagger(E_k\identity_M - G)^{-1}\mathcal{C} 
\ee
and obtain the following expression for the S-matrix,
\be
\boxed{
S(k) = -(\identity_N + e^{-ik}X(k))(\identity_N+e^{ik}X(k))^{-1}} \; .
\label{eq:lattice-S-X}
\ee
We assume here that $E_k$ is not an eigenvalue of $G$ so that $A$ is invertible.

We now express $X(k)$ in terms of the eigenvalues $\{\omega_i\}$ of $G$; these are the normal mode frequencies of the central system, which before coupling to the chains is equivalent to a collection of uncoupled oscillators with frequency $\omega_i$. 

Since $G$ is a Hermitian matrix, it can be diagonalized by a unitary transformation $U$, so we have 
\begin{equation}
    G = UDU^\dagger 
\end{equation} 
where 
\begin{equation}
    D = \text{diag}(\omega_1, \omega_2, \dots, \omega_M) \; .
\end{equation}
Defining
\be
\hat{\mathcal{C}} = U^\dagger \mathcal{C} \; ,
\ee
we can write
\be
X(k) = \hat{\mathcal{C}}^\dagger(E_k\identity_M - D)^{-1}\hat{\mathcal{C}} \;,
\ee
so $X(k)$ is an $N\times N$ matrix with elements
\be
X_{ab} = \sum_{i = 1}^M\frac{\hat{\mathcal{C}}_{ia}^*\hat{\mathcal{C}}_{ib}}{E_k - \omega_i} \;.
\ee
Alternatively, for each oscillator, we can define a row vector
\begin{equation}
    v_i = \begin{pmatrix}
        \hat{\mathcal{C}}_{i1} & \hat{\mathcal{C}}_{i2} & \dots & \hat{\mathcal{C}}_{iN}
    \end{pmatrix}
\end{equation}
which contains the oscillator's couplings to each of the $N$ chains.
Then
\begin{equation}
    X(k) = \sum_{i = 1}^M\frac{v_i^\dagger v_i}{E_k - \omega_i} \;.
\end{equation}
Grouping oscillators with the same eigenvalue and defining $X(k)=\mathcal X(E_k)$ so that $\mathcal X$ is a function of the energy, we have
\begin{equation}
    \mathcal X(Z)=\sum_\omega\frac{W_\omega}{Z-\omega} \;,
    \qquad W_\omega=\sum_{i:\,\omega_i=\omega}v_i^\dagger v_i \;.
    \label{eq:lattice-weights}
\end{equation}
Here, $v_i^\dagger v_i$ is a positive semi-definite matrix of rank at most one so $W_\omega$ is also a positive semi-definite matrix. Comparing with \ref{eq:many-HN-representation}, we see that $-\mathcal X(Z)$ is a matrix Herglotz--Nevanlinna function. We can obtain any Herglotz--Nevanlinna function of this form for a finite set $\{\omega_a\}$ by choosing $G$ with $\omega_a$ having multiplicity equal to $\text{Rank}(W_{\omega}) = r_a$ and couplings $v_{a_i}$ equal to the rows of an $r_a \times N$ matrix $B_{\omega_a}$ for which $W_{\omega_a}=B_{\omega_a}^\dagger B_{\omega_a}$.

For real $0<k<\pi$ away from the poles, $X(k)$ is Hermitian. The two
factors $\identity_N+e^{\pm ik}X(k)$ in (\ref{eq:lattice-S-X}) are
commuting adjoints and are invertible, so $S^\dagger S=\identity_N$.

\subsubsection{Continuum limit of the discrete model}

We would now like to show that by taking appropriate limits in our discrete model, we can obtain any of the continuum scattering systems studied in section 3. There, we found that for $N$ continuous leads the scattering matrix acts as $-\identity$ on a subspace $\mathcal D$ and
\begin{equation}
    \mathcal S(k) =
    [i\hat k\identity-\Lambda_+(k^2)][i\hat k\identity+\Lambda_+(k^2)]^{-1} 
    \label{eq:continuum-S-analytic}
\end{equation}
on the complementary subspace, where $\Lambda(z)$ is a matrix Herglotz-Nevanlinna function with absolutely continuous measure vanishing on $(0,\infty)$.

We start with the form of the scattering matrix $S$ that we found for
$N$ chains coupled to $M$ oscillators,
\begin{equation}
    S = -(\identity_N + e^{-ik}X(k))(\identity_N + e^{ik}X(k))^{-1} \;,
    \qquad
    X(k) = \sum_{i=1}^M\frac{v_i^\dagger v_i}{E_k-\omega_i} \;.
\end{equation}
As before, $v_i$ is a row vector containing the $i$th oscillator's
couplings to each of the $N$ chains. For each oscillator, we control $v_i$
and $\omega_i$, and this adds an independent term to $X(k)$. If we choose each $v_i^\dagger$ to live in the orthogonal subspace $\mathcal D^\perp$, then $X(k)$ vanishes on
$\mathcal D$ and $S$ equals $-\identity$ on this subspace for every $k$ and in the small $k$ limit. In the following construction we focus on the remaining subspace $\mathcal D^\perp$.

To take the small-$k$ limit, we introduce a small parameter $\epsilon$ that we can think of as a lattice spacing.
We assign the \(n\)th lead site the coordinate \(x_n=-n\epsilon\), so that \(\epsilon\) is the distance between neighboring lead sites and the physical momentum is $ \hat{k}  = k/\epsilon$. To obtain the continuum kinetic energy in units where \(\hbar^2/(2m)=1\), we measure energy relative to the $k=0$ state and set 
\begin{equation}
z=  (E_k+2)/\epsilon^2 = \hat{k}^2 + {\cal O}(\epsilon^2) \qquad \qquad E_k = -2 + \epsilon^2 z \; .
\end{equation}
We will hold $\hat{k}$ fixed in the limit where $\epsilon \to 0$. At fixed $z$,
both factors $e^{\pm ik}$ tend to one. If $\identity+X(k)$ has an
invertible limit, the scattering matrix therefore tends to $-\identity$.
For the response of the central system to survive, we tune the
oscillators so that
\begin{equation}
    X(k_\epsilon(z))=-\identity-\epsilon\Lambda(z)+ o(\epsilon) \;.
    \label{eq:discrete-X-scaling}
\end{equation}
The leading identity matrices now cancel. Substituting
$e^{\pm ik}=1\pm i\epsilon\hat k+O(\epsilon^2)$ gives precisely the
continuum scattering matrix of (\ref{eq:many-S}),
\begin{equation}
    \mathcal S(\hat{k})=[i\hat k\identity-\Lambda_+(\hat{k}^2)]
                        [i\hat k\identity+\Lambda_+(\hat{k}^2)]^{-1} \;.
    \label{eq:continuum-S-analytic}
\end{equation}
It remains to show that we can obtain any allowed $\Lambda(z)$. We recall that from
(\ref{eq:many-HN-representation}), this takes the form
\begin{equation}
    \Lambda(z)=Q+Lz+\int_{\mathbb R}
          \left(\frac{1}{t-z}-\frac{t}{1+t^2}\right)d\Sigma(t) \;,
    \qquad Q=Q^\dagger\;,\quad L\geq0 \;,
    \label{eq:discrete-target-HN}
\end{equation}
with positive measure $d\Sigma$ that has restriction described above.

First consider the case where $d \Sigma$ is purely atomic and localized to a finite set $\{t_a\}$  with positive semidefinite matrix weights $W_a$. Absorbing the finite subtraction
into a constant $Q_{\rm f}$, this gives 
\begin{equation}
    \Lambda(z)=Q_{\rm f}+Lz+\sum_a\frac{W_a}{t_a-z} \;.
    \label{eq:discrete-rational}
\end{equation}
As we discussed in the spectral representation section above, we can represent each weight as a sum of rank-one matrices $w_i^\dagger w_i$ where $w_i$ is a row vector, so we would like to get 
\begin{equation}
    X = -\identity - \epsilon \Lambda(z) + o(\epsilon) =  -\identity - \epsilon \left(Q_{\rm f}+Lz+\sum_i\frac{w_i^\dagger w_i}{t_i-z} \right) + o(\epsilon)\; ,
    \label{eq:discrete-rational2}
\end{equation}
where each $a$ in the previous sum is replaced by $\text{rank}(W_a)$ index values.

To obtain the various terms in $X$, we split the oscillators into four groups with different scalings of
$\Delta \omega_i = \omega_i + 2$ (the oscillator energy minus the minimum lead energy) and $v_i$:

First, we consider  oscillators with $\Delta \omega_i=\delta_i$ nonzero and 
fixed as $\epsilon \to 0$  and $v_i$ also fixed in the limit. These each contribute a term to $X(k)$
of the form
\begin{equation}
    \frac{v_i^\dagger v_i}{\epsilon^2z-\delta_i}
       =-\frac{v_i^\dagger v_i}{\delta_i}+O(\epsilon^2) \;.
\end{equation}
For appropriate choices of $v_i$ and $\delta_i$, we can get any Hermitian matrix $H$, e.g. by taking $\delta_i = -1/\lambda_i$ for each non-zero eigenvalue of $H$ (including multiplicity) and $v_i^\dagger$ to be the associated unit-normalized eigenvector. Combined with another Hermitian matrix contribution $H_1$ that we identify below, this will allow us to set the leading $\epsilon$-independent term in $X$ to $-\identity$.

Next, we want the $Q_{\rm f}$ term, which contributes $-\epsilon Q_{\rm f}$
to $X(k)$. Here, we again keep $\Delta \omega_i = \delta_i$ fixed but take
$v_i=\sqrt\epsilon\,\hat v_i$. The leading contribution is now
$-\epsilon\hat v_i^\dagger\hat v_i/\delta_i$. We can make this equal to the Hermitian matrix $\epsilon Q_f$ as above, for example by taking $\{\hat v_i^\dagger\}$ to be a basis for the space spanned by the nonzero eigenvectors of $Q_f$ and $\delta_i= 1/\lambda_i$ where $\lambda_i$ is the eigenvalue of $Q_f$ corresponding to $\hat v_i^\dagger$.

To get the $Lz=L\hat k^2$ term, we can take $\Delta \omega_i=\epsilon\hat\omega_i$ and
$v_i=\sqrt\epsilon\,\hat v_i$. Then each oscillator contributes
\begin{equation}
    \frac{\epsilon\hat v_i^\dagger\hat v_i}
         {\epsilon^2 z-\epsilon\hat\omega_i}
       =-\frac{\hat v_i^\dagger\hat v_i}{\hat\omega_i}
        -\epsilon z\frac{\hat v_i^\dagger\hat v_i}{\hat\omega_i^2}
        +O(\epsilon^2) \;.
\end{equation}
Here, we can arrange that the second term equals $-\epsilon z L$ for any positive semi-definite $L$, for example by letting $\{\hat v_i^\dagger\}$ be a basis for the space spanned by the nonzero eigenvectors of $L$ and taking $\hat{\omega}_i^2= 1/\lambda_i$ where $\lambda_i$ is the eigenvalue of $L$ corresponding to $\hat v_i^\dagger$. The leading term is the Hermitian matrix $H_1$ mentioned earlier that contributes to the leading $-\identity$ in $X$.

Finally, to get a term corresponding to $t_i$ in the final sum, we can take 
$\Delta \omega_i=\epsilon^2 t_j$ and $v_i=\epsilon^{3/2}\tilde w_i$.
The contribution from this contribution is exactly
\begin{equation}
    \frac{\epsilon^3\tilde w_i^\dagger\tilde w_i}
         {\epsilon^2z-\epsilon^2t_j}
       =-\epsilon\frac{\tilde w_i^\dagger\tilde w_i}{t_j-z} \;.
\end{equation}
as desired.

Thus, the four groups of oscillators together give precisely the desired expression for $X$.

We'll now consider the case with a  general measure $d\Sigma$ that can include continuous parts or an infinite set of points. We would like to show that a general $\Lambda(z)$ with such a measure can be obtained via a limit where the number of oscillators goes to infinity. To do this, we can choose a finite energy range $-[E_0,E_0]$ and divide the range into $\mathcal{N}$ equal disjoint intervals $I_a$ of size $\delta E$. In each interval $I_a$, choose a point $t_a$ (e.g. the midpoint of the interval) and let 
\begin{equation}
W_a = \int_{I_a} d \Sigma
\end{equation}
be the matrix-valued measure for that interval. Now, we can perform the discrete construction above with the chosen $\{t_a\}$, the associated $W_a$, the matrix $L$ associated with $\Lambda(z)$ and 
\begin{equation}
    Q_{\rm f}=Q-\sum_a\frac{t_a}{1+t_a^2}W_a \;.
    \label{eq:discrete-subtraction}
\end{equation}
This defines $\Lambda_{\mathcal{N}, E_0}(z)$ that approximates $\Lambda(z)$. Explicitly, we have
\begin{equation}
\Lambda_{\mathcal{N}, E_0}(z) = Q + Lz + \sum_a W_a\left({1 \over t_a - z} - {t_a \over 1+ t_a^2}\right) \; .
\end{equation}
The last term is the integral of a step function $K^\mathcal{N}_z(t)$ defined to be $\left({1 \over t_a - z} - {t_a \over 1+ t_a^2}\right)$ on interval $I_a$. For $\mathcal{N} \to \infty$, this step function converges uniformly to $K_z(t) = \left({1 \over t - z} - {t \over 1+ t^2}\right)$ on $[-E_0,E_0]$ and so we have 
\begin{equation}
\lim_{\mathcal{N} \to \infty} \sum_a W_a\left({1 \over t_a - z} - {t_a \over 1+ t_a^2}\right) = \lim_{\mathcal{N} \to \infty} \int_{-E_0}^{E_0} dt K^\mathcal{N}_z(t) =  \int_{-E_0}^{E_0} dt K_z(t) 
\end{equation}
since the difference between the last two integrals is bounded above by the finite measure of $[-E_0,E_0]$ times the vanishing maximum of $|K^\mathcal{N}_z(t) - K_z(t)|$.

Finally, we can take \(E_0 \to \infty\). Noting that \(\lvert K_z(t)\rvert\leq C_z/(1+t^2)\), and that the general representation of a Herglotz-Nevanlinna function requires 
\(\int_{\mathbb R}(1+t^2)^{-1}\operatorname{tr}d\Sigma(t)<\infty\) we conclude that
\begin{equation}
\lim_{E_0\to\infty}\lim_{\mathcal N\to\infty}
\Lambda_{\mathcal N,E_0}(z)=\Lambda(z) \;.
\end{equation}

Thus the limit $\epsilon\to 0$, followed by $\mathcal N\to\infty$
and $E_0\to\infty$, recovers the prescribed response $\Lambda(z)$ at
each fixed $z=E+i\eta$ with $\eta>0$. Taking $\eta\downarrow0$ last
gives the boundary value $\Lambda_+(E)$ and hence, by
(\ref{eq:many-S}), the prescribed scattering matrix for almost every
$E>0$.

\section{Higher-dimensional scattering via free one-dimensional leads}
\label{sec:radial-scattering-channels}

In this final section, we note that the class of models we have discussed in this paper can also be used directly to describe higher-dimensional scattering systems.

As a specific example, consider a particle of mass $M$ scattering from a
hard sphere of radius $R$. The wavefunction vanishes at the surface, and
spherical symmetry ensures that the angular momentum sectors do not mix.
Writing the exterior wavefunction as
\begin{equation}
    \Psi(r,\Omega)=\frac{1}{r}\sum_{\ell,m}u_{\ell m}(r)Y_{\ell m}(\Omega),
    \qquad r>R ,
\end{equation}
we obtain an independent radial equation for each $(\ell,m)$. Define
$\kappa=\hbar^2/(2M)$ and use the reduced Hamiltonian $h=H/\kappa$ in
what follows. At physical energy $E=\kappa k^2$ the radial equation is
\begin{equation}
    h_\ell u_{\ell m}=k^2u_{\ell m},\qquad
    h_\ell=-\frac{d^2}{dr^2}+\frac{\ell(\ell+1)}{r^2},\qquad
    u_{\ell m}(R)=0 .
\end{equation}
For an incoming particle in the $(\ell,m)$ sector, define the reflection
amplitude $r_\ell(k)$ by
\begin{equation}
    u_{\ell m}(r)=e^{-ikr}+r_\ell(k)e^{ikr}+o(1)
    \qquad (r\to\infty).
\end{equation}

We now show that the same reflection amplitude can be obtained from a free
one-dimensional lead coupled to a finite-dimensional central system.
Identify the lead coordinate $x$ with $r-R$. In this coordinate the incoming
and outgoing waves have a common factor $e^{-ikR}$. After normalizing the
incoming amplitude to one, the free-lead solution we want is
\begin{equation}
    \psi(x)=e^{-ikx}+\hat r_\ell(k)e^{ikx},\qquad
    \hat r_\ell(k)=e^{2ikR}r_\ell(k).
\end{equation}

For $\ell=0$ the radial lead is already free. The Dirichlet condition
$\psi(0)=0$ gives $\hat r_0(k)=-1$.

For $\ell=1$, the incoming and outgoing radial solutions are
$e^{\mp ikr}(1\mp i/(kr))$, respectively. Imposing the wall condition gives
\begin{equation}
    \hat r_1(k)=-\frac{kR-i}{kR+i}.
\end{equation}
Using (\ref{r_lambda}), we find $\Lambda(z)=Rz$ with $z=k^2$.
According to (\ref{Lambda2}), we can realize this in the derivative-coupling
model (\ref{Anonzero}) with a one-dimensional central component,
$K_0=\alpha=0$ and $\langle w|w\rangle=1/R$. Choosing $w=-1/\sqrt R$,
the states are $(\psi,\chi)$ with $\chi\in\mathbb C$, and the reduced
Hamiltonian and its domain are specified by
\begin{equation}
    h(\psi,\chi)=\left(-\psi'',-\frac{\psi'(0)}{\sqrt R}\right),
    \qquad \psi\in H^2(0,\infty),\qquad \chi=\sqrt R\,\psi(0).
\end{equation}
The central eigenvalue equation then gives
$\psi'(0)+Rk^2\psi(0)=0$, as required.

For general $\ell$, we can reproduce the scattering amplitude with
$\lceil\ell/2\rceil$ central states. To see this, consider one step of
a unitary transformation that lowers the centrifugal term and adds one state to the center.\footnote{Related transformations were considered  in~\cite{Guliyev2023}.} We use $r\geq R$ during the transformation
and shift to $x=r-R$ at the end. For a radial function $u$ with
Hamiltonian $h_j$, $j\geq1$, set $d=2j-1$ and define
\begin{equation}
 \begin{aligned}
    F(r)&=\int_r^\infty s^{-j}u(s)\,ds,\\
    v(r)&=u(r)-d\,r^{j-1}F(r),&
    \chi&=-\sqrt d\,R^{d/2}F(R).
 \end{aligned}
 \label{eq:radial-free-step}
\end{equation}
The map $u\mapsto(v,\chi)$ is unitary.\footnote{Using $F'=-r^{-j}u$,
one finds $|u|^2-|v|^2=-d(r^d|F|^2)'$. The boundary term at infinity
vanishes by Cauchy--Schwarz, giving $\|u\|^2=\|v\|^2+|\chi|^2$.
The inverse is $u(r)=v(r)-r^{-j}[\sqrt d\,R^{d/2}\chi+
d\int_R^r s^{j-1}v(s)\,ds]$.}
Applying the map to $h_j u$ gives the transformed Hamiltonian action
\begin{equation}
    v\longmapsto h_{j-2}v,\qquad
    \chi\longmapsto-\sqrt{d/R}\,[v'(R)-(j-1)v(R)/R],
\end{equation}
where $h_{-1}$ and $h_0$ both denote the free differential expression.
The endpoint data transform according to
\begin{equation}
    u(R)=v(R)-\sqrt{d/R}\,\chi,\qquad
    u'(R)+\frac{j}{R}u(R)=v'(R)-\frac{j-1}{R}v(R).
\end{equation}
These identities carry any existing endpoint coupling through the next
step. For the initial hard wall and $j=1$, they give precisely the
one-state model above. For a scattering solution at $k>0$, the correction
$v(r)-u(r)$ is $O(1/r)$ at infinity, so the map preserves both the incoming
and the outgoing coefficients.

Starting from $j=\ell$, each step lowers $j$ by two and adds one central
state. For even $\ell$ the last step is $j=2$, and for odd $\ell$ it is
$j=1$. In either case the resulting lead is free. Taking the orthogonal
direct sum of these unitary maps over all $(\ell,m)$ therefore gives an
exact representation of the hard sphere by countably many free leads
coupled to a central Hilbert space.

The same exterior transformations apply to a bounded real potential
$V(\mathbf x)$ that vanishes for $r>R$. We retain the wavefunction inside
the ball as part of the central system and apply (\ref{eq:radial-free-step})
only to the exterior channels. The endpoint identities above carry the
matching of the interior and exterior values and radial derivatives into
the new representation. For a spherically symmetric potential the leads
scatter independently. Without spherical symmetry, the scattering can mix angular momenta,
so a particle incident on one lead can emerge as a superposition of states on the various outgoing leads.

For this effective description of the scattering system, the S-matrix can be described in terms of an infinite-dimensional $\Lambda(z)$. This description is closely related to R-matrix theory \cite{WignerEisenbud1947,LaneThomas1958}, which similarly seeks to summarize the effects of a central system by an effective momentum-dependent matrix whose indices label angular momentum sectors. Our description takes the additional step of transforming the exterior system into an equivalent one where we have 1D free particle leads with additional central states.

\section{Discussion}

Making use of the existing literature, our paper describes everything that can possibly happen in the unitary scattering of a one-dimensional non-relativistic particle with an arbitrary number of polarizations or input/output channels and shows that we can reproduce this physics using limits of a very simple class of discrete systems. We can think of this as a toy version of a much more interesting general problem: can we obtain any unitary S-matrix via the limit of a discrete system?

As a concrete next step, it would be interesting to consider scattering systems where the leads are replaced by free 1D quantum field theories and where particle number is not required to be conserved in the interaction with the central system. Again, we can try to characterize the most general scattering matrix and ask whether it can be reproduced in the limit of a sequence of discrete systems where the central system has a finite number of degrees of freedom.  In this case, we will require at least some particle non-conserving terms in the central system Hamiltonian.  

\section{Relation to earlier work}

In this section, we attempt to describe in detail the previous literature in which many of the results reviewed in our treatment have already appeared. A reader consulting this literature should keep in mind that our function $\Lambda(z)$ or its negative inverse may alternatively be called the $R$-matrix, the logarithmic derivative, the Weyl function or $M$-function, the Dirichlet-to-Neumann map, Kre\u{\i}n's $Q$-function, or the impedance.

\paragraph{Boundary response functions in scattering theory.}
The idea of replacing a scattering system by an effective boundary interaction goes back to the $R$-matrix theory of nuclear reactions of Wigner and Eisenbud~\cite{WignerEisenbud1947}, reviewed in~\cite{LaneThomas1958}. They divided configuration space into an interior region, where the dynamics may be arbitrarily complicated, and exterior channels, where the motion is free, and showed that the interior affects the scattering matrix only through a matrix $R(E)$ relating the values and the normal derivatives of the channel wavefunctions on the dividing surface. Up to conventions, our $\Lambda$ is minus the inverse of this $R$-matrix, evaluated at the ends of the leads. Wigner subsequently isolated the analytic property that characterizes such functions: continued to complex energies, they map the upper half-plane to itself~\cite{Wigner1951,WignerVonNeumann1954}. Functions with this property are what mathematicians call Herglotz--Nevanlinna functions, and Wigner's expansion $R(E)=\sum_\lambda\gamma_\lambda^2/(E_\lambda-E)$ over the energy levels of the interior region is a representation of the form (\ref{eq:herglotz-representation}) with a purely atomic measure. In a complementary approach, Feshbach~\cite{Feshbach1958}  obtained an effective, energy-dependent interaction given by the resolvent of the eliminated degrees of freedom. Our expressions (\ref{Lambda1}) and (\ref{eq:many-example-resolvent}) are of exactly this type.

\paragraph{The most general S-matrix and causality.}
The question of the most general reflection amplitude $r(k)$ also has a long history. Sch\"utzer and Tiomno~\cite{SchutzerTiomno1951} related the analytic properties of $S(k)$ to causality, and van Kampen~\cite{VanKampen1953} showed that, for a scatterer of finite radius, a causality condition (the probability of finding the particle outside the scatterer can never exceed one) constrains $S(k)$ strongly enough to yield a general representation, from which the properties that Wigner found for the $R$-function follow. A related consequence is Wigner's lower bound on the energy derivative of the phase shift, i.e.\ on the time delay~\cite{Wigner1955,Nussenzveig1972}. These works start from general principles rather than from a Hamiltonian. We proceed in the opposite direction: we construct all Hamiltonians with the required structure, recover the same analytic structure from self-adjointness, and learn in addition that every function in the resulting class is realized by some system.

\paragraph{Self-adjoint extensions into a larger Hilbert space.}
The mathematical framework behind Sections 2 and 3 is the theory of self-adjoint extensions (see~\cite{BonneauFarautValent2001} for an introduction aimed at physicists). Von Neumann's original theory~\cite{VonNeumann1930} determines the boundary conditions that make an operator self-adjoint on a given Hilbert space; for the free half-line these are $\psi(0)=0$ or $\psi'(0)=\alpha\psi(0)$ with real $\alpha$, i.e.\ a constant $\Lambda$. Na\u{\i}mark and Kre\u{\i}n~\cite{Naimark1943,Krein1946} considered instead self-adjoint extensions that act in a Hilbert space larger than the original one. This is precisely our setting: the lead Hamiltonian is extended to a self-adjoint operator on the direct sum of the lead and central Hilbert spaces, the latter being the ``exit space'' of this literature. Kre\u{\i}n's formula for the resolvents of such extensions and the closely related work of \v{S}traus~\cite{Straus1954} show that, seen from the original space alone, such an extension acts as a boundary condition that depends on the energy through a Herglotz--Nevanlinna function. For general Sturm--Liouville operators, the equivalence between boundary conditions that depend on the eigenvalue parameter and self-adjoint problems in an enlarged space was developed in generality by Dijksma, Langer and de Snoo~\cite{DijksmaLangerDeSnoo1987}. In the modern formulation in terms of boundary triples and their Weyl functions~\cite{DerkachMalamud1991,BehrndtHassiDeSnoo2020}, Derkach, Hassi, Malamud and de Snoo encode the effect of the added space in an energy-dependent ``boundary relation'' and prove that, conversely, every Nevanlinna family arises in this way~\cite{DerkachHassiMalamudDeSnoo2006,DerkachHassiMalamudDeSnoo2009}. This is the converse statement that we quote in Section 3; in our notation, a Nevanlinna family is a matrix function $\Lambda(z)$ together with a fixed subspace $\mathcal D$ of lead amplitudes on which the boundary condition is of Dirichlet type. Dijksma and Langer give an explicit matrix parametrization when the added space is finite-dimensional~\cite{DijksmaLanger2017}.

The propositions of Section~\ref{sec:Many} can be viewed as an elementary version of these results for the special case of free leads. We describe the allowed boundary data as a Lagrangian subspace labeled by a unitary operator $U$, following~\cite{Harmer2000,BoossBavnbekZhu2013}. Eliminating the central system then produces the function $F(z)$ of Section 3, which is the transfer function of a unitary operator colligation in the sense of Liv\v{s}ic and Brodski\u{\i}~\cite{Livsic1973,Brodskii1978}; $\Lambda$ is its Cayley transform.

\paragraph{Solvable models: internal structure and quantum graphs.}
Concrete models of this type were introduced by Pavlov, who enriched a zero-range interaction with an ``internal structure'': a finite-dimensional Hilbert space with its own Hamiltonian, coupled to the external particle through the boundary condition~\cite{Pavlov1984} (see~\cite{Pavlov1987,AlbeverioKurasov2000} for reviews). This is our finite-dimensional central system. Kurasov~\cite{Kurasov1992} studied precisely the single-lead case, a free half-line coupled to a finite-dimensional internal space, and found a reflection amplitude of the form (\ref{r_lambda}) with $\Lambda$ a rational Herglotz--Nevanlinna function, as in the finite-dimensional examples of Section 2.

The multi-lead problem has been studied extensively under the name of quantum graphs: networks of one-dimensional wires joined at vertices~\cite{Kuchment2008,BerkolaikoKuchment2013}. The scattering problem on graphs with semi-infinite leads was formulated by Gerasimenko and Pavlov~\cite{GerasimenkoPavlov1988}; see also~\cite{ExnerSeba1989}. For leads meeting at a single vertex with no internal degrees of freedom, Kostrykin and Schrader~\cite{KostrykinSchrader1999} derived the scattering matrix for the most general self-adjoint vertex condition, and Harmer~\cite{Harmer2000} parametrized these conditions by a unitary matrix. Our formula (\ref{eq:many-S-transfer}) reduces to theirs when the central system is absent, in which case $F(z)$ is a constant unitary matrix. Any unitary matrix can be obtained in this way as the S-matrix at one prescribed energy~\cite{KostrykinSchrader2000}, but its dependence on energy is then fixed. When the leads are instead attached to a compact graph, the compact part can be eliminated in favor of an energy-dependent vertex condition given by its Dirichlet-to-Neumann map, or $M$-function~\cite{Kuchment2008,Kurasov2024}, just as we eliminate the central system in Section 3; an explicit scattering matrix has also been obtained for half-lines attached to a compact Riemannian manifold~\cite{BruningGeyler2003}. Such systems serve as models of chaotic scattering~\cite{KottosSmilansky2003} and of junctions of quantum wires; for example, Pavlov~\cite{Pavlov2007} placed a finite internal Hamiltonian at the vertex of a star graph and fitted the resulting scattering matrix to that of a realistic junction over an interval of energies. All of these are special cases, with particular central systems, of the general structure described in Section 3.

\paragraph{The scattering matrix, the Weyl function, and unitarity.}
When the central system is a particle on a second half-line with a potential, $\Lambda$ is the classical Weyl--Titchmarsh function~\cite{Weyl1910,Teschl2014}: the logarithmic derivative at the junction of the solution that is square integrable at infinity. Behrndt, Malamud and Neidhardt expressed the scattering matrix for a general pair of self-adjoint extensions in terms of the corresponding abstract Weyl function~\cite{BehrndtMalamudNeidhardt2008Weyl}. They also treated ``open'' systems, in which the particle can escape into additional channels and the scattering matrix for the channels of interest is one block of a larger unitary matrix~\cite{BehrndtMalamudNeidhardt2007Open}. 

\paragraph{Discrete models and their continuum limits.}
The discrete model of Section 4 is also built from familiar ingredients. Its single-particle sector, a set of discrete levels coupled to a continuum, is a version of the Friedrichs model~\cite{Friedrichs1948}, known in atomic and condensed matter physics as the Fano--Anderson model~\cite{Fano1961,Anderson1961}. The exact scattering matrix for a finite system attached to tight-binding leads is the lattice form of a standard result of nuclear and mesoscopic physics, in which the leads enter only through a self-energy added to the Hamiltonian of the finite system~\cite{MahauxWeidenmuller1969,FisherLee1981,Datta1995,SadreevRotter2003}. Equivalent formulas appear in the literature on quantum walks, where scattering from a graph with semi-infinite paths attached serves as a model of computation~\cite{VarbanovBrun2009,ChildsGosset2012}, and in the mathematical literature~\cite{FedorovPavlov2006}. Our rewriting (\ref{eq:lattice-S-X}) makes the Herglotz--Nevanlinna structure explicit: the response function $X$ is a finite sum of pole terms, one for each oscillator. That an arbitrary response of this kind can be produced by independent resonators is analogous to Foster's reactance theorem for lossless electrical circuits~\cite{Foster1924}, and an abstract theorem realizing every matrix Herglotz--Nevanlinna function as the impedance of a conservative system was given by Belyi, Hassi, de Snoo and Tsekanovski\u{\i}~\cite{BelyiHassiDeSnooTsekanovskii2006}.

The continuum limit of such models is less well explored. At low energies, lattice scattering is universal: for a quadratic dispersion relation, the S-matrix generically approaches a limit corresponding to total reflection~\cite{WangGullansNaWhitsittGorshkov2022}. In our model, this is the statement that $S\to-\identity$ unless the oscillators are tuned as in (\ref{eq:discrete-X-scaling}). Aharony and Entin-Wohlman~\cite{AharonyEntinWohlman2009} showed that a tight-binding junction reproduces a given continuum matching condition only if its parameters scale in a specific way with the lattice constant, and Cheon, Exner and Turek~\cite{CheonExnerTurek2010} showed that every energy-independent vertex condition can be approximated using auxiliary edges whose lengths shrink to zero. The question addressed in Section 4 is how to choose actual site energies and hopping amplitudes so that a prescribed energy-dependent $\Lambda(z)$ emerges in the limit.

\paragraph{Higher-dimensional scattering.}
The reduction of higher-dimensional scattering to one-dimensional channels in Section 5 is in the spirit of $R$-matrix theory, which treats each partial wave as a channel but retains the centrifugal barrier in the exterior region~\cite{LaneThomas1958}. We take one further step and remove the barrier by a unitary transformation, at the cost of a finite number of additional central states for each partial wave. The  transformations relating radial Hamiltonians with neighboring angular momenta are classical~\cite{InfeldHull1951}; the integral transform (\ref{eq:radial-free-step}) has the form of the double commutation method of Gesztesy and Teschl~\cite{GesztesyTeschl1996}, which combines two such steps. The observation that an inverse-square singularity can be traded for a boundary condition depending rationally on the energy is due to Guliyev~\cite{Guliyev2023}, who used Darboux transformations on a finite interval with the singularity at an endpoint. Here we apply the same mechanism to the exterior region $r>R$, where the endpoint is regular and the transformation must carry along the matching condition to the interior.

\section*{Acknowledgements}

MVR would like to thank Justine Munich, Ryan Kaufmann, and Erin Crawley who worked on related projects in the past that helped motivate the present work. This work is supported in part by the National Sciences and Engineering Research Council of Canada (NSERC) and the Simons Foundation via a Simons Investigator Award. During this project, ChatGPT Astra and Claude Fable were used to point out relevant results from past literature, to help compile the literature guide in section 7, and to suggest the proposition in section 2.1.3 and steps of its proof in the appendix. 
\appendix

\section{Operator theory primer}
\label{sec:primer}

In this appendix, we review a few aspects of operators defined on infinite-dimensional Hilbert spaces that don't appear in the finite-dimensional discussion. 

When describing an unbounded operator $A$ on infinite-dimensional Hilbert space $\mathcal{H}_c$, it is essential to specify the domain $D(A)$ of the operator. This is generally not all of $\mathcal{H}_c$ but rather some subspace. When defining a quantum theory, we want to be able to time-evolve arbitrary Hilbert space states; for this purpose, it is enough that the domain of the Hamiltonian is dense in $\mathcal{H}_c$, i.e. that for every Hilbert space vector we can find a vector in the domain that is arbitrarily close to this.

In order to conserve probability during evolution, a Hamiltonian operator needs to be self-adjoint. Self-adjointness generalizes the concept of being Hermitian for finite dimensions; in infinite dimensions we need to check both that the action of an operator is the same as the action of its adjoint and that the two operators have the same domain. 

For an operator $A$ with a dense domain, the domain of the adjoint operator $A^*$ is defined by 
\begin{equation}
 f \in D(A^*)\quad\Longleftrightarrow\quad
 \text{there is a }g\text{ such that }\ip{f}{Au}=\ip{g}{u}
 \text{ for every }u\in D(A) \; .
 \label{DefAdj}
\end{equation}
The fact that the domain of $A$ is dense implies that the $g$ is unique when it exists, and this defines the action of the adjoint: $A^*f=g$.

An operator is \emph{symmetric} if
\begin{equation}
 \ip{f}{Au}=\ip{Af}{u}\qquad(f,u\in D(A)) \;.
\end{equation}
For a symmetric operator, we thus have $ D(A) \subset D(A^*)$ and $A^* = A$ on $\Dom(A)$ since in this case $g=Af$ satisfies the condition on the right side of \ref{DefAdj}. However, the domain of $A^*$ can in general be larger than the domain of $A$. A symmetric operator $A$ is \emph{self-adjoint} if in addition
\begin{equation}
 D(A)= D(A^*) \;.
\end{equation}
Self-adjointness allows unitary evolution
$U(t)=e^{-itA}$ to be defined on the whole Hilbert space. 

To illustrate these points, consider the Hilbert space $\mathcal{H}_c = L^2(0,\infty)$ and the operator $A$ defined by 
\begin{equation}
A\psi(x) = -\psi''(x) \qquad D(A) = \{H^2(0,\infty), \psi(0) = \psi'(0) = 0\} \; .
\end{equation}
We can check that the operator $A$ is symmetric on its domain:
\begin{equation}
\langle \psi| A \chi \rangle - \langle A \psi| \chi \rangle = \int_0^\infty dx (- (\psi^*)''(x) \chi(x) +  \psi^*(x) \chi''(x)) =  \int_0^\infty dx {d \over dx}(- (\psi^*)'(x) \chi(x) +  \psi^*(x) \chi'(x)) = 0 \; .
\end{equation}
Here, the boundary terms cancel because the domain specifies that the wavefunction and its derivative vanish at $x=0$.

The operator $A$ is not self-adjoint since its adjoint has a larger domain. We can check that for any $u$ in $D(A)$, and any $\psi$ in the larger domain 
\begin{equation}
D(A^*) = H^2(0,\infty) \; ,
\end{equation}
the state $g$ with wavefunction $-\psi''$ satisfies 
\begin{equation}
0 = \ip{\psi}{Au}-\ip{g}{u} = \int_0^\infty dx {d \over dx}(- (\psi^*)'(x) u(x) +  \psi^*(x) u'(x)) \; .
\label{ueq}
\end{equation}
The boundary terms cancel without restricting $\psi(0)$ or $\psi'(0)$ since we are already assuming $u(0) = u'(0)=0$. Thus, the adjoint is defined by
\begin{equation}
A^*\psi(x) = -\psi''(x) \qquad D(A^*) = H^2(0,\infty) \; .
\end{equation}

If we instead start with the operator $\hat{A}$ defined by
\begin{equation}
\hat{A}\psi(x) = -\psi''(x) \qquad D(\hat{A}) = \{H^2(0,\infty), \psi(0) = 0\} \; ,
\end{equation}
we find that the domain of the adjoint is the same as $D(\hat{A})$; since the domain no longer requires $u'(0) = 0$, the boundary terms in (\ref{ueq}) only cancel in general if we require $\psi(0)=0$.

For a self-adjoint operator, there is a spectral theorem that allows us to define unitary evolution on the full Hilbert space (essentially by representing the state as a sum/integral of energy eigenstates and evolving each of those through multiplication by the phase $e^{-iEt/\hbar}$). No such construction is possible for an operator like $A$ that is not self-adjoint.

\section{Proof of Proposition 1}

In this appendix we prove Proposition \ref{Prop1} for the single-lead case using the general  results of section 3. 
\label{app:single-boundary-proof}

We start with the general characterization in~\ref{sec:Many}, specializing to $N=1$. In this case,
the space of allowed quadruples is
\begin{equation}
\mathcal L
=
\{(G_0\chi,G_1\chi,\chi,T\chi):\chi\in D(T)\}.
\end{equation}
The uniqueness condition (\ref{eq:many-unique}) is automatically satisfied since $\chi = 0 \implies T \chi =0$. Thus, according to Propositions 2 and 3, $H$ is self-adjoint if and only if
\begin{equation}
\mathcal L=\mathcal L^{\perp_\Omega}.
\end{equation}
We now show that the listed conditions in Proposition \ref{Prop1} are necessary and sufficient.

\medskip
\noindent
\emph{Necessity.}
Suppose that $H$ is self-adjoint. The density of $D(H)$
implies that $D(T)$ is dense in $\mathcal H_c$.
Also, the vanishing of $\Omega$ on $\mathcal L$ gives
exactly the identity~\eqref{sym}. Next, we show that the map
\begin{equation}
G:D(T)\longrightarrow\mathbb C^2,
\qquad G\chi=(G_0\chi,G_1\chi),
\end{equation}
is onto. Otherwise, the set of possible $(G_0\chi,G_1\chi)$ would be a subspace of $\mathbb{C}^2$, so we could choose an orthogonal element $(-p,q)$. For this pair, the orthogonality gives
\begin{equation}
-\overline p\,G_0\chi + \overline q\,G_1\chi=0
\qquad\text{for every }\chi\in D(T).
\end{equation}
This would imply
\begin{equation}
(q,p,0,0)\in\mathcal L^{\perp_\Omega}=\mathcal L.
\end{equation}
But the only element of $\mathcal L$ with central input
$\chi=0$ is the zero quadruple, a contradiction.

Next, we'll show that $T$ is closed. To see this, choose
$\chi_0,\chi_1\in D(T)$ with
\begin{equation}
G\chi_0=(1,0),\qquad G\chi_1=(0,1).
\end{equation}
Applying~\eqref{sym} with these fixed vectors in turn shows that
\begin{equation}
\begin{aligned}
G_0\chi &= \langle\chi_1,T\chi\rangle-\langle T\chi_1,\chi\rangle,\\
G_1\chi &= \langle T\chi_0,\chi\rangle-\langle\chi_0,T\chi\rangle.
\end{aligned}
\end{equation}
This gives
\begin{equation}
|G_0\chi|+|G_1\chi|
\leq C\bigl(\|\chi\|+\|T\chi\|\bigr) \qquad \qquad C = 2 \max(\|\chi_0\|,\|\chi_1\|,\|T\chi_0\|,\|T\chi_1\||) \; .
\end{equation}
Consequently, if $\chi_n\to\chi$ and $T\chi_n\to\eta$,
then $G_0\chi_n$ and $G_1\chi_n$ converge as well.
Since $\mathcal L=\mathcal L^{\perp_\Omega}$ is closed,
the limiting quadruple belongs to $\mathcal L$.
Therefore $\chi\in D(T)$ and $T\chi=\eta$, proving
closedness.

Finally, defining
\begin{equation}
S=T\big|_{\ker G_0\cap\ker G_1}.
\end{equation}
we need to show that the properties of $S$ in condition 1 of the proposition are satisfied. First, we can show that $S=T^\dagger$ by noting that
\begin{equation}
\begin{aligned}
\chi\in D(T^\dagger),\quad T^\dagger\chi=\eta
&\iff
\langle\chi,T\xi\rangle-\langle\eta,\xi\rangle=0
\quad\text{for every }\xi\in D(T)\\
&\iff
(0,0,\chi,\eta)\in\mathcal L^{\perp_\Omega}\\
&\iff
(0,0,\chi,\eta)\in\mathcal L\\
&\iff
\chi\in D(S),\quad S\chi=\eta.
\end{aligned}
\end{equation}
Since $T$ is closed and densely defined, $S=T^\dagger$
is closed and densely defined, and
\begin{equation}
S^\dagger=T^{\dagger\dagger}=T.
\end{equation}
By construction \(S\) is a restriction of \(T\), so \(S\subset S^\dagger\) which implies that \(S\) is symmetric.
This proves all three stated conditions.

\medskip
\noindent
\emph{Sufficiency.}
Conversely, suppose that the three conditions hold. By definition,
$D(S)=\ker G_0\cap\ker G_1$ and $S\xi=T\xi$ for $\xi\in D(S)$.
In particular, $D(H)$ contains\footnote{The first summand is the space of compactly supported smooth functions.}
$C_c^\infty(0,\infty)\oplus D(S)$, so $H$ is densely defined.

Recall that the space of allowed boundary data is
\begin{equation}
\mathcal L
=\{(G_0\xi,G_1\xi,\xi,T\xi):\xi\in D(T)\}.
\end{equation}
By \eqref{sym}, the form $\Omega$ vanishes on every pair of
elements of $\mathcal L$. Thus $\mathcal L\subseteq\mathcal L^{\perp_\Omega}$.

For the reverse inclusion, take
$X=(q,p,\chi,\eta)\in\mathcal L^{\perp_\Omega}$.
For every $\xi\in D(S)$, both boundary values of $\xi$ vanish,
so $(0,0,\xi,S\xi)\in\mathcal L$. Testing $X$ against these
elements gives
\begin{equation}
\langle\chi,S\xi\rangle=\langle\eta,\xi\rangle
\qquad\text{for every }\xi\in D(S).
\end{equation}
By the definition of the adjoint, $\chi\in D(S^\dagger)$ and
$S^\dagger\chi=\eta$. Condition~1 therefore gives
$\chi\in D(T)$ and $\eta=T\chi$.

It remains to identify $q$ and $p$. Testing $X$ against
$(G_0\xi,G_1\xi,\xi,T\xi)$ for arbitrary $\xi\in D(T)$
and substituting $\eta=T\chi$ gives
\begin{equation}
0=\overline q\,G_1\xi-\overline p\,G_0\xi
  +\langle\chi,T\xi\rangle-\langle T\chi,\xi\rangle.
\end{equation}
Using \eqref{sym}, we obtain
\begin{equation}
\overline{(q-G_0\chi)}\,G_1\xi
-\overline{(p-G_1\chi)}\,G_0\xi=0
\qquad\text{for every }\xi\in D(T).
\end{equation}
By condition~2, we may choose $(G_0\xi,G_1\xi)=(0,1)$
and $(1,0)$ in turn. These choices give $q=G_0\chi$ and
$p=G_1\chi$, respectively. Hence
$X=(G_0\chi,G_1\chi,\chi,T\chi)\in\mathcal L$.

We have proved $\mathcal L=\mathcal L^{\perp_\Omega}$.
Our Propositions 2 and 3 now imply that $H$ is self-adjoint.

\bibliographystyle{jhep}
\bibliography{references}
\end{document}